%% file: panscales-qed-shower.tex
\documentclass[a4paper,11pt]{article}
\pdfoutput=1 
\RequirePackage{snapshot}  
\usepackage{jheppub} 
\usepackage{bm,amsmath,amssymb,slashed,graphicx,%
            enumerate,alltt,xspace,multirow,xcolor,mathrsfs}
\usepackage{fancyvrb}
\usepackage{booktabs,tabularx}
\usepackage{graphicx}
\usepackage{subcaption}
\usepackage{xspace}
\usepackage{cancel}
\usepackage[utf8]{inputenc} 
\usepackage[compat=1.0.0]{tikz-feynman}
\usepackage{scalerel}
\usepackage{layouts}
\usepackage{adjustbox}
\usepackage{pdflscape}
\usepackage[normalem]{ulem} 
\usepackage{lineno}
\usepackage{wasysym}

\usepackage{algorithm}
\usepackage[noEnd=true]{algpseudocodex}

\newcommand{\alphaQED}{\alpha_{\rm QED}}
\newcommand{\QED}{{\rm QED}}
\newcommand{\QCD}{{\rm QCD}}

\newcommand{\fbar}{{\bar f}}

\newcommand{\Jbar}{{\bar J}}

\newcommand{\ps}{\text{\sc ps}}

\newcommand{\dd}{\mathrm{d}}

\newcommand{\ktcut}{k_{t,\mathrm{cut}}}
\newcommand{\DL}{\text{DL}}
\newcommand{\NDL}{\text{NDL}}
\newcommand{\NNDL}{\text{NNDL}}

\newcommand\betaps{\beta_\text{\textsc{ps}}}

\usepackage[capitalise]{cleveref}
\usepackage{placeins}
\makeatletter
\g@addto@macro\bfseries{\boldmath}
\makeatother

\definecolor{labelkey}{rgb}{0,0.5,0.0}
\definecolor{royalpurple}{rgb}{0.47, 0.32, 0.66}

\usepackage{listings}
\definecolor{darkred}{rgb}{0.6,0.0,0}
\definecolor{darkgreen}{rgb}{0,0.4,0}

\definecolor{grey}{rgb}{0.5,0.5,0.5}
\definecolor{rust}{rgb}{0.9,0.4,0.0}
\definecolor{lightblue}{rgb}{0.0,0.5,1.0}
\definecolor{dipole_blue}{HTML}{0068FF}
\definecolor{dipole_red}{HTML}{FF0000}

\allowdisplaybreaks 

\definecolor{semiblue}{rgb}{0.3,0.3,0.8}
\newcommand{\logbook}[2]{}

\newcommand{\codefont}[1]{\texttt{#1}}

\newcommand{\NODS}{\codefont{NODS}\xspace}

\newcommand{\panscales}{{PanScales}\xspace}

\newcommand{\GeV}{\;\mathrm{GeV}}

\newcommand{\as}{\alpha_s}
\newcommand{\MSbar}{\ensuremath{\overline{\text{MS}}}}
\newcommand{\MSB}{\MSbar}

\newcommand{\ptilde}{{\widetilde p}}
\newcommand{\mtilde}{{\widetilde m}}

\newcommand{\nc}{N_\text{\textsc{c}}}

\newcommand{\qbar}{{\bar q}}
\newcommand{\pbar}{{\bar p}}

\newcommand{\itilde}{{\widetilde \imath}}
\newcommand{\jtilde}{{\widetilde \jmath}}
\newcommand{\kT}{k_t}
\newcommand{\lnv}{\text{ln}v}

\definecolor{dipolered}{RGB}{255, 0, 0}
\definecolor{dipolegreen}{RGB}{0,0,0}
\definecolor{dipoleblue}{RGB}{148,148,208}

\PassOptionsToPackage{hypertexnames=false}{jheppub}

\tikzstyle{block} = [rectangle, minimum width=1.0cm, minimum height=0.75cm, thin, draw=black]
\tikzstyle{blob} = [circle, minimum width=0.5cm, thin, draw=black]
\tikzset{blackarrow/.style={-stealth, semithick, draw=black}}
\tikzset{connection/.style={inner sep=0,outer sep=0}}

\newcolumntype{C}{>{\centering\arraybackslash}X}

\title{Coherent final-state QED radiation in logarithmically accurate parton showers}

\preprint{\small OUTP-26-16P}

\newcommand{\OXaff}{Rudolf Peierls Centre for Theoretical Physics,
  Department of Physics, Parks Road,
  University of Oxford, Oxford OX1 3PU, UK}
\newcommand{\ASCaff}{All Souls College, Oxford OX1 4AL, UK}

\author[a]{Samuel D. Bates,}%
\author[a]{Matvei V. Kuzmin,}%
\author[a,b]{Gavin P. Salam}%

\affiliation[a]{\OXaff}
\affiliation[b]{\ASCaff}

\date{Received: date / Accepted: \today}

\abstract{
We formulate next-to-leading logarithmic (NLL) final-state parton showers with interleaved
QCD and QED radiation, including photon emission and splitting.
Focusing on $\gamma^*/Z$ decay within the PanScales framework,
we construct an algorithm that accounts for the fully coherent
structure of soft-photon radiation. It relies on an upper bound on
the QED emission kernel, allowing photon emissions to be generated
within a dipole shower framework with a subsequent veto step.
We validate the logarithmic accuracy of our
implementation through a range of comparisons with analytic and
numerical resummations in joint QCD+QED. These cover
event shapes, fragmentation functions and the Lund subjet multiplicity,
as well as a test specifically focusing on
the QED interference pattern at next-to-double-logarithmic (NDL) accuracy.
For the multiplicity, we derive the analytical NDL result in joint
QCD+QED, adding QED and mixed QCD--QED terms to the known pure-QCD
result.

}

\keywords{
  QCD, Parton Shower, QED, Resummation, LHC, LEP
  \\[4em]
  \textit{For the purpose of Open Access, the authors have applied a CC BY
  public copyright licence to any Author Accepted Manuscript (AAM)
  version arising from this submission.}
}

\begin{document}
\maketitle


\section{Introduction}

As the Large Hadron Collider (LHC) explores the electroweak scale and the energy frontier with
continually increasing luminosity, the demands on the accuracy of predictions from parton showers
grow ever more challenging.
Although suppressed by the electromagnetic coupling, QED radiation
becomes relevant once parton-shower predictions are required at high
accuracy: depending on the observable, QED contributions can be of the
order of a few percent, see e.g.\ Ref.~\cite{Pelliccioli:2023zpd} or Section~\ref{sec:pheno} of this work.
Moreover, for leptonically decaying resonances, such as  
Higgs decays to four leptons ($H \to Z Z^* \to 4 \ell$) \cite{ATLAS:2026hsl,CMS:2023gjz}, 
Drell-Yan production of leptons ($Z/\gamma^* \to \ell \bar{\ell}$) \cite{CMS:2026fvm,ATLAS:2024xxl}, 
or the $W$-boson decays used to measure the $W$ mass ($W \to \ell \nu$) \cite{ATLAS:2024erm,CMS:2024lrd}, 
QED radiation constitutes the dominant final-state shower
contribution.
These considerations together
make QED emissions an increasingly necessary component for
high-precision event generators, especially
as experimental uncertainties shrink and the QCD predictions become
more accurate.

From the point of view of perturbative quantum field theory, QED emissions give rise to logarithmically enhanced
radiation patterns, reflecting the structure of soft and collinear divergences in analogy with QCD. Parton
showers provide powerful numerical tools for resumming such enhanced contributions for a wide range
of observables. While conventional parton showers generally achieve leading-logarithmic (LL) accuracy
for suitable classes of observables, recent developments have extended their accuracy to
next-to-leading-logarithmic (NLL, $\alpha_s^n L^n$) order in pure 
QCD~\cite{Dasgupta:2018nvj, Dasgupta:2020fwr, Hamilton:2023dwb, Forshaw:2020wrq, Nagy:2020dvz, Nagy:2020rmk, Herren:2022jej,Preuss:2024vyu}.
The current state of the art for QCD showers is approaching next-to-next-to-leading 
logarithmic (NNLL, $\alpha_s^n L^{n-1}$) accuracy \cite{FerrarioRavasio:2023kyg,vanBeekveld:2024wws,vanBeekveld:2026klt}, and with the ``phenomenological'' 
power counting $\alpha_\mathrm{QED} \sim \alpha_s^2$, NLL QED effects can enter at the same parametric order as NNLL
QCD terms.
Thus, the main goal of this paper is to formulate and implement a
final-state parton shower with interleaved QCD and QED emissions that
achieves NLL accuracy jointly for both.

Another relevant focus of this work is the treatment of the fully coherent QED radiation pattern. 
In conventional QCD showers, a probabilistic description of soft radiation is obtained
in the large-$N_c$ limit, in which the colour configuration can be represented as a set of incoherently
radiating colour dipoles. No analogous limit exists in QED: the soft-photon radiation pattern
receives contributions from every pair of charged particles, including negative charge correlators
between particles with charges of the same sign. Existing QED showers
~\cite{Hoeche:2009xc,Sjostrand:2001yu,Bierlich:2022pfr,Kleiss:2017iir, Skands:2020lkd,
Gellersen:2021caw, Bellm:2015jjp, Masouminia:2026nvg, Lonnblad:1992tz}
address this problem in different ways.
The \textsc{Sherpa} shower and the default \textsc{Pythia} shower
maintain positive-definite radiation probabilities by restricting the
evolution to oppositely charged dipole ends
or selected charge pairings, thereby approximating the full multipole
pattern~\cite{Hoeche:2009xc,Sjostrand:2001yu,Bierlich:2022pfr}. 
Interleaved QCD and QED showering is also available in
\textsc{Herwig}~\cite{Bellm:2015jjp,Masouminia:2026nvg}, and it is our
understanding that it involves similar approximations.
The \textsc{Vincia} shower implements the full coherent emission
kernel by partitioning the photon-emission phase space into sectors
according to the pair of charged particles relative to which the
emitted photon has the lowest transverse momentum
\cite{Kleiss:2017iir, Skands:2020lkd}.\footnote{It remains to be
  established whether sector showers can be made logarithmically
  accurate, and as such we don't consider sectoring in this work.}
The \textsc{Dire} shower decomposes the soft-photon pattern into contributions from all
possible charged radiator--recoiler pairs, dealing with negative contributions from 
the like-charged pairs through a weighted Sudakov veto algorithm~\cite{Gellersen:2021caw}.

Specialised QED-only event generators have also tackled the problem of QED coherence.
The 
\textsc{Horace}~\cite{CarloniCalame:2006zq} and \textsc{Babayaga}~\cite{CarloniCalame:2001ny} 
parton showers randomly sample the angles of emitted photons from the coherent distribution. 
An alternative approach is Yennie--Frautschi--Suura (YFS)
exponentiation~\cite{Yennie:1961ad}, which resums the full coherent soft-photon structure and may be extended to 
capture the correct collinear photon radiation behaviour 
as recently shown for initial-state
radiation~\cite{Price:2026uwc}.
This method `dresses' an existing matrix element with photon radiation, 
rather than generating interleaved QED and QCD radiation. 
YFS is commonly used for simulating photon radiation from hadron
decays,
notably in the \textsc{Sherpa} module 
\textsc{Photons}~\cite{Schonherr:2008av,Krauss:2018djz} and in the \textsc{Herwig} module \textsc{Sophty}~\cite{Hamilton:2006xz}. 
It has also been used in 
\textsc{Kkmc}~\cite{Jadach:1999vf}, and extended to include $\gamma \to f \fbar$ effects~\cite{Flower:2022iew}.
Photos~\cite{Barberio:1990ms,Davidson:2010ew}, widely used
in experiments, similarly dresses decays with final-state photons, using a collinear
approximation with matrix-element corrections instead of YFS.

This paper is organised as follows. In Sec.~\ref{sec:multipole_algorithm} we describe an algorithm that accounts
for the fully coherent emission pattern in the soft limit while
retaining the underlying dipole scaffolding
commonly used in QCD parton showers.
In Sec.~\ref{sec:implementation} we discuss the implementation of this
for an interleaved QCD--QED shower within
the PanScales framework.
We retain the existing PanScales kinematic maps and focus on the
modification of the traditional dipole structure when photon emissions
and photon splittings are introduced.
In Sec.~\ref{sec:validation} we define 
the criteria for logarithmic accuracy for an interleaved shower and validate the accuracy
of our showers by performing a series of all-order tests. A special focus of this section is studying
the impact of the full interference structure on logarithmic accuracy.
In Sec.~\ref{sec:maintaining-panscales-features} we discuss how certain PanScales features, 
such as quark and lepton masses, matching to a fixed-order calculation and 
spin correlations, are maintained when QED emissions are introduced.
Sec.~\ref{sec:pheno} shows a brief study of the phenomenological
impact for LEP observables at parton level.
In Appendix~\ref{app:paccept_proof}, we prove the bound underlying the
algorithm described in Sec.~\ref{sec:multipole_algorithm}, while
Appendix~\ref{app:analytics-multiplicity} discusses
the QCD+QED resummation of the Lund multiplicity.

\section{An algorithm for coherent photon emission}
\label{sec:multipole_algorithm}
As compared to QCD, one of the chief challenges which comes with creating a QED 
parton shower is correctly capturing the full interference structure associated 
with photon emission. Many QCD parton showers, including those in the \panscales 
family, are based upon a colour-dipole picture which derives from the limit in which the 
number of colours ($N_c$) is large.
In this picture, each colour-connected pair of particles forms a QCD dipole $[ij]$, and the emission 
probability in the soft limit is the sum of that for each dipole:
\begin{equation}
  \label{eq:diff_em_prob_qcd}
  \dd \mathcal{P}_\mathrm{QCD}
  \overset{\mathrm{soft}}{=}
  4 \pi \alpha_s \,
  C
  \sum_{ [ij]\in ^\text{QCD}_\text{dipoles}} 
  \left[
    \frac{
      2 \, \ptilde_i \cdot \ptilde_j
    }{
      (\ptilde_i \cdot k) (\ptilde_j \cdot k)
    }
    -
    \frac{
      \mtilde_i^2
    }{
      (\ptilde_i \cdot k)^2
    }
    -
    \frac{
      \mtilde_j^2
    }{
      (\ptilde_j \cdot k)^2
    }
  \right]
  \dd \Phi_\mathrm{soft},
\end{equation}
where $C = C_F = C_A/2$ in the large-$N_c$ limit, the momenta $\ptilde_i$ are 
the pre-branching momenta satisfying $\mtilde_i^2 = \ptilde_i^2$ and 
$k$ is the momentum of the soft gluon. 
Every term corresponding to a colour dipole $[ij]$ in Eq.~\eqref{eq:diff_em_prob_qcd} is individually positive, meaning each may 
be interpreted as a probability for that dipole to branch.
This large-$\nc$ limit means that there is no interference between
colour dipoles.
Each quark (gluon) is a member of only one (two) colour dipoles,
yielding $\mathcal{O}(n)$ dipoles in total for $n$ partons.

\begin{figure}[t]
    \centering
    \begin{minipage}[t]{0.48\textwidth}
        \centering
       \scalebox{0.62}{\input{figs/dipoles-true.tex}}
    \end{minipage}
    \hfill
    \begin{minipage}[t]{0.48\textwidth}
        \centering
        \scalebox{0.62}{\input{figs/dipoles-pairs.tex}}
    \end{minipage}
    \caption{
      Illustration of possibilities for pairing particles into dipoles in an event with two electron-positron pairs, 
      for the true QED emission probability (left) and in the 
      pairing approximation (right). Same-sign pairs (negative
      contributions to Eq.~(\ref{eq:diff_em_prob_true})) are drawn 
      in \textcolor{dipole_blue}{\textbf{blue}}, while opposite-sign pairs (positive
      contributions to Eq.~(\ref{eq:diff_em_prob_true})) are drawn in
      \textcolor{dipole_red}{\textbf{red}}. 
    }
    \label{fig:pairing-alg-illustrations}
\end{figure}
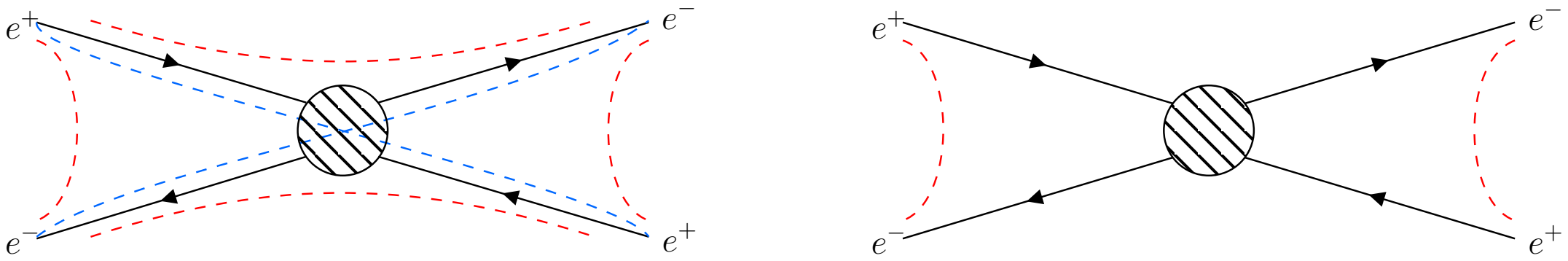

For QED emissions, 
by contrast, the differential emission probability is a sum over all possible pairs of 
charged particles in the event (see e.g.\ \cite{Kleiss:2017iir})
\begin{align}
  \label{eq:diff_em_prob_true}
  \notag \dd \mathcal{P}_{2n \to 2n + \gamma}
  &\overset{\mathrm{soft}}{=}
  - 4 \pi \alphaQED \sum_{i < j}^{2n} 
  Q_i Q_j
  \left[
    \frac{
      2 \, \ptilde_i \cdot \ptilde_j
    }{
      (\ptilde_i \cdot k) (\ptilde_j \cdot k)
    }
    -
    \frac{
      \mtilde_i^2
    }{
      (\ptilde_i \cdot k)^2
    }
    -
    \frac{
      \mtilde_j^2
    }{
      (\ptilde_j \cdot k)^2
    }
  \right]
  \dd \Phi_\mathrm{soft}
  \\
  &\;\equiv
  4 \pi \alphaQED \;a_\mathrm{total}(\ptilde_1, \dots, \ptilde_{2n}, k)\; \dd \Phi_\mathrm{soft},
\end{align}
where we define the soft emission kernel $a_\mathrm{total}$ and
explicitly make use of an assumption of zero net charge in the final
state. 
Here our $\ptilde_i$ are the momenta of particles of electric charge $Q_i$, with $i = 1, \dots, 2n$ and $k$ is the momentum of a soft photon 
emission. In order to be next-to-double logarithmically (NDL) accurate for observables such as multiplicity, the 
shower is required to reproduce the emission probability introduced in Eq.~\eqref{eq:diff_em_prob_true}.
Interpreting Eq.~\eqref{eq:diff_em_prob_true} within the dipole picture is not straightforward, however: 
the appearance of terms with negative prefactors spoils the
interpretation of each term as a direct emission probability.  
An example of all the pairings represented in Eq.~\eqref{eq:diff_em_prob_true} is given in 
Fig.~\ref{fig:pairing-alg-illustrations} (left). 

In what follows we present a method to reproduce the correct multipole photon emission pattern in Eq.~\eqref{eq:diff_em_prob_true}
without introducing negative event weights into the shower algorithm. Given that the charged particles in an event can be partitioned into non-overlapping pairs of equal and opposite charge, one may 
use these pairs to generate a trial photon emission, each with a positive-definite emission probability, 
as in a QCD parton shower. 
We will use such pairings to oversamples emissions according to the
differential emission probability, replacing
$a_\mathrm{total}$ 
in Eq.~\eqref{eq:diff_em_prob_true} with the approximate emission kernel 
\begin{equation}\label{eq:emission-kernel-pairs}
  a_\mathrm{pairs}(\ptilde_1, \dots, \ptilde_{2n}, k)
  = n
  \sum_{
      \{i,j\} \in^\text{QED}_\text{pairings}
  }^{n} 
  Q_i^2
  \left[
    \frac{
      2 \, \ptilde_i \cdot \ptilde_j
    }{
      (\ptilde_i \cdot k) (\ptilde_j \cdot k)
    }
    -
    \frac{
      \mtilde_i^2
    }{
      (\ptilde_i \cdot k)^2
    }
    -
    \frac{
      \mtilde_j^2
    }{
      (\ptilde_j \cdot k)^2
    }
  \right]\,,
\end{equation}
where the sum runs over the charged pairs $\{i,j\}$ described
above\footnote{For a pair such as $1,2$, the sum includes only the
  $\{1,2\}$ entry, not $\{2,1\}$.}
and $Q_i^2 = Q_j^2$ is the
squared charge of each member of the pair.  An example of these
pairings is illustrated in Fig.~\ref{fig:pairing-alg-illustrations}
(right).
Note the enhancement factor $n$ in front of the sum in
Eq.~(\ref{eq:emission-kernel-pairs}).
We then only accept the emission 
with probability 
\begin{equation}\label{eq:multipole-correction}
  P^\gamma_\mathrm{accept} \left(
    \ptilde_1, \dots, \ptilde_{2n}, k
  \right)
  =
  \frac{
    a_\mathrm{total}(\ptilde_1, \cdots, \ptilde_{2n}, k)
  }{
  \, a_\mathrm{pairs}(\ptilde_1, \cdots, \ptilde_{2n}, k)
  }
  \leq 1\,.
\end{equation}
The inequality in Eq.~\eqref{eq:multipole-correction} holds at all
points in phase space, for arbitrary massive $\ptilde_i$, as we prove
in Appendix~\ref{app:paccept_proof}.
We also show in Appendix~\ref{app:paccept_proof} that
this is a special case of a more general family of upper bounds. 
Without the enhancement factor $n$ in
Eq.~(\ref{eq:emission-kernel-pairs}) the
$P^\gamma_\mathrm{accept}\leq 1$ bound would not be guaranteed to hold
for arbitrary event configurations.
Note that for massless particles with charges of equal magnitude, this
bound is saturated when the momenta of all positive (or all negative)
charged particles are aligned with an arbitrary unit vector
$\hat{\boldsymbol{n}}$ and the photon is collinear to that direction.
If additionally all oppositely charged particles are also aligned, the
bound is saturated for any photon direction.\footnote{Such
  configurations are rare, and one could also hope to be able to
  identify a bound that is somewhat lower, at the expense of
  introducing a dependence on the event kinematics.
  This would be of particular interest for events with high
  multiplicities of charged particles.
}

For simplicity, we focus below on massless
quarks and leptons.
The generalisation to the massive case is straightforward and is also
implemented in the shower. We return to the massive case in more
detail in Sec.~\ref{sec:masses}. 
\section{Implementation within \panscales}
\label{sec:implementation}

\subsection{Photon emission}\label{sec:implementation-photon-emission}

To implement Eqs.~(\ref{eq:emission-kernel-pairs}) and
(\ref{eq:multipole-correction}) into a shower, we need not only the
colour dipoles upon which the PanScales QCD showers are based, but
additionally the QED pairing dipoles that enter in
Eq.~(\ref{eq:emission-kernel-pairs}).
For brevity below, we will refer to these simply as the QED dipoles,
where the two ends of any given QED dipole always have equal and
opposite charge.
If one begins the shower from such a set of QED dipoles (e.g.\ a
single QED dipole for $\gamma^*/Z \to q\bar q$), this pairing structure can be 
maintained throughout the shower evolution by associating each new
fermion-antifermion pair created by 
$g \to q \bar{q}$ and $\gamma \to f \bar{f}$ branchings with a new QED dipole.\footnote{
  The pairings that we describe are one possible choice.
  However, in the soft limit, the shower results will be independent
  of that choice, since the $P^\gamma_\text{accept}$ factor corrects
  for the inaccuracy of whichever pairing was chosen.  }
With the multipole correction incorporated, the
shower's total differential photon emission probability becomes a sum
running over the QED dipoles consisting of pre-branching particles
$\{\itilde, \jtilde\}$,
\begin{equation}
  \dd \mathcal{P}^{f \to f \gamma}
  = P_\mathrm{accept}^\gamma \hspace{-1em}
  \sum_{
    \substack{
      \{\itilde, \jtilde\}
       \in^\text{QED}_\text{dipoles}
    }
  }\hspace{-0.8em}
  \frac{n \,  \alphaQED^\mathrm{eff}(k_t)}{\pi}
  \left[
    g(\bar\eta) a_k P_{\itilde \to i k}(a_k)
    +
    g(-\bar\eta) b_k P_{\jtilde \to j k}(b_k)
  \right]
  \dd \lnv \,
  \dd \bar\eta \,
  \frac{\dd \phi}{2\pi}\,.
  \label{eq:photon_emission_rate_shower}
\end{equation}
The factor $P_\mathrm{accept}^\gamma$, which accounts
for the interference structure of the photon emission pattern
as discussed in Eq.~\eqref{eq:multipole-correction},
is implemented by an additional step in the shower's Sudakov veto
algorithm.
The factor $n$ in Eq.~\eqref{eq:photon_emission_rate_shower}
is equivalent to the factor $n$ in front of the sum in
Eq.~(\ref{eq:emission-kernel-pairs}).
We introduce the effective QED coupling 
\begin{equation}\label{eq:K-CMW-QED}
  \alphaQED^\mathrm{eff}(\kT)
  =
  \alphaQED(\kT)
  \left(1 + \frac{K^\mathrm{QED}}{2\pi} \alphaQED(\kT) \right)\,,
\end{equation}
with $\alphaQED(\kT)$ the two-loop $\MSB$ coupling
and $K^\mathrm{QED} = - 10N^{(2)}/9$ the analogue of the CMW factor \cite{Catani:1990rr},
accounting for inclusive higher-order corrections to soft photon radiation,
where $N^{(n)} \equiv N_c\sum_q Q_q^n + \sum_\ell Q_\ell^n$.\footnote{
  This correction
  can be extracted from the QED cusp anomalous dimension,
  see e.g.\ Refs.~\cite{Bacchetta:2018dcq, Grozin:2015kna}.
}
The running of the couplings is discussed below in Sec.~\ref{sec:implementation-coupling-running}.

The remaining parameters are standard ingredients from the PanScales $e^+ e^-$ showers: $a_k$ and $b_k$ are defined as light-cone momentum fractions of 
the emitted particle with respect to the pre-branching momenta (i.e.\ \mbox{$p_k = a_k \ptilde_i + b_k \ptilde_j + \kT$} with 
\mbox{$\kT \cdot \ptilde_i = \kT \cdot \ptilde_j = 0$}).\footnote{
  This holds for $\itilde, \jtilde$ massless. For the case $\ptilde_i^2, \ptilde_j^2 \neq 0$, $a_k$ and $b_k$ are defined with respect to lightlike 
  vectors whose three-momenta coincide with $\ptilde_i, \ptilde_j$ in the dipole rest frame (see
  Ref.~\cite{vanBeekveld:2026wnj} for more details).
}
The function $g(\bar \eta)$ is present to provide a smooth transition in branching probability 
between the two ends of the dipole, and its form differs between PanScales showers~\cite{Dasgupta:2020fwr}. 
The PanScales ordering variable is defined as $v = k_t e^{-\beta |\bar{\eta}|}$ where $0 \leq \beta < 1$, and $\bar{\eta}$ is a 
rapidity-like variable. 
We also use the definition 
of the photon emission splitting function
\begin{equation}
  P_{\itilde \to i k}(z) = Q_{\itilde}^2 \, \frac{1 + \left(1 - z\right)^2}{z}.
\end{equation}
\subsection{Photon splitting}
In order to utilise the existing PanScales kinematic maps, which describe $2 \to 3$ branchings,
we must designate a partner particle to absorb the recoil in each
photon splitting $\gamma \to f \fbar$.
We will use the term photon pseudo-dipole to refer to the combination
of a photon (emitter) and its recoil partner (spectator).
Unlike in a QCD shower, where the recoil for a gluon splitting is
naturally assigned to its colour-connected neighbours, there is no
such natural candidate for a photon splitting, which makes the choice
of spectator arbitrary (this question is discussed extensively in
Ref.~\cite{Kleiss:2017iir}).

Mirroring the kinematic treatment of gluon splitting in 
a traditional colour-dipole shower, we associate a photon with two photon pseudo-dipoles as 
illustrated in Fig.~\ref{fig:dipole-illustrations}(a), which means that every photon splitting
has two potential recoil partners.
When the first photon is emitted
from a $q\qbar$ pair, the quark and antiquark serve as the two potential recoil partners. When new photons 
are emitted from the same $q\qbar$ pair, they are inserted into the existing photon pseudo-dipole
chain as illustrated in Fig.~\ref{fig:dipole-illustrations}(b). In this case the potential
recoil partner for a photon splitting can be either of the original partons, or another photon.
When the photon splits into a fermion-antifermion pair, we connect the new $f\fbar$ 
pair through a photon pseudo-dipole chain
with the original $q\qbar$ pair (see Fig.~\ref{fig:dipole-illustrations}(c)).
The new $f\fbar$ pair is assigned an independent QED dipole as discussed in Sec.~\ref{sec:implementation-photon-emission}.
When the new $f\fbar$ pair subsequently emits a photon, this photon will initiate a new photon pseudo-dipole
chain detached from the original one (see Fig.~\ref{fig:dipole-illustrations}(d)). This set of rules self-consistently
describes all the possible shower histories.
\begin{figure}[htbp]
    \centering
    \begin{minipage}[t]{0.48\textwidth}
        \centering
        \input{figs/photon-emission-dipole-illustration.tex}
        \caption*{(a) Photon emission from a $q \bar q$ pair.}
    \end{minipage}
    \hfill
    \begin{minipage}[t]{0.48\textwidth}
        \centering
        \input{figs/multiple-photon-emission-dipole-illustration.tex}
        \caption*{(b) Emission of multiple photons from the same $q \bar{q}$ pair.}
    \end{minipage}
    \begin{minipage}[t]{0.48\textwidth}
        \centering
        \input{figs/photon-splitting-dipole-illustration.tex}
        \caption*{(c) Photon emission and subsequent splitting from a $q \bar q$ pair.}
    \end{minipage}
    \begin{minipage}[t]{0.48\textwidth}
        \centering
        \input{figs/photon-splitting-then-emission-dipole-illustration.tex}
        \caption*{(d) Photon emission from the secondary lepton pair in the configuration in (c).}
    \end{minipage}
    \caption{
      Illustration of conventions for dipoles handling photon emission and splitting. 
      QCD dipoles are drawn in {\color{dipolered}\textbf{red}}, while
      QED dipoles are drawn in  
      {\color{dipolegreen}\textbf{black}} and photon pseudo-dipoles are drawn in {\color{dipoleblue}\textbf{lavender}}. 
    }
    \label{fig:dipole-illustrations}
\end{figure}

We make the slightly unusual choice of connecting the new $f \fbar$ 
pair to the dipole
chain that emitted the photon (Fig.~\ref{fig:dipole-illustrations} (c) and (d)) for two reasons. First, no dipoles are
destroyed upon branching, which simplifies bookkeeping. Second, PanScales has the 
option of storing the directional difference between the two ends of
each dipole, so that dot products can be evaluated precisely in numerically extreme regimes;
keeping all emissions from the original
pair connected via dipoles makes this straightforward, and is essential for the logarithmic 
accuracy tests of Sec.~\ref{sec:validation}.

Using this convention to describe the structure of dipoles in the parton shower,
we arrive at the differential probability for a photon splitting 
within the PanScales framework, which reads
\begin{equation}
  \dd \mathcal{P}^{\gamma \to  f \bar f}
  =
  \sum_{
    \substack{
      \{\itilde, \jtilde\}
    }
  }
  \frac{\alphaQED^\mathrm{eff}(k_t)}{\pi}
  \left[
    \delta_{\itilde \gamma} \, g(\bar\eta) a_k \bar{P}_{\itilde \to i k}(a_k)
    +
    \delta_{\jtilde \gamma} \, g(-\bar\eta) b_k \bar{P}_{\jtilde \to j k}(b_k)
  \right]
  \dd \lnv \,
  \dd \bar\eta \,
  \frac{\dd \phi}{2\pi}\,,
  \label{eq:differential_photon_splitting_prob}
\end{equation}
where the $ \{\itilde, \jtilde\}$ sum now runs over photon pseudo-dipoles.
The Kronecker deltas  
$\delta_{\itilde \gamma}$ prevent fermions from acting as emitters in 
photon splittings, and are defined via $\delta_{\itilde \gamma} = 1$ if $\itilde$ is a photon 
and 0 otherwise. This is an artefact of fermions participating 
in photon pseudo-dipoles.
As seen in Fig.~\ref{fig:dipole-illustrations}, we represent a 
photon as the ends of two distinct photon pseudo-dipoles. We divide the $\gamma \to f \bar{f}$ splitting function into two 
parts, in analogy with the treatment of gluon branchings in the PanScales QCD showers \cite{Dasgupta:2020fwr}. 
This reads
\begin{equation}
  P_{\gamma \to f \fbar}(z)
  =
  \frac{1}{2} \bar{P}_{\gamma \to f \fbar}(z)
  +
  \frac{1}{2} \bar{P}_{\gamma \to f \fbar}(1-z)\,,
\end{equation}
with
\begin{equation}
  \frac{1}{2} \bar{P}_{\gamma \to f \fbar}(z) =  N_c^{(f)} Q_f^2
  \left( 
    (1 - z)^2 - \frac{w_{f \bar{f}}}{2}(1-2z)
  \right)\,,
\end{equation}
where $0 \leq w_{f \bar{f}} \leq 1$ is a free parameter controlling how the photon's branching probability is 
divided between  the two dipoles (again, in analogy to
  the PanScales QCD showers),  
and $N_c^{(f)}$ is 1 for lepton splittings and 3 for quark splittings.
\subsection{Running of the couplings}
\label{sec:implementation-coupling-running}
One of the essential ingredients for achieving NLL accuracy for event-shape observables is the correct
treatment of the running of both the strong and QED couplings up to two loops. At two loops, the evolution
equations for both couplings read
\begin{align}
    \frac{\dd \ln \alpha_{s}(\mu^2)}{d\ln\mu^2} &= -\beta_0 \alpha_{s}  -\beta_1 \alpha_{s}^2
    - \beta_{0,1}\,\alpha_s \alpha_{\QED}\,+\dots\,,\label{eq:running-couplings1}
    \\
    \frac{\dd \ln \alpha_{\QED}(\mu^2)}{d\ln\mu^2} &= -\beta'_0 \alpha_{\QED}  -\beta'_1 \alpha_{\QED}^2
    - \beta'_{0,1}\,\alpha_{\QED} \alpha_s\,+\dots\,.\label{eq:running-couplings2}
\end{align}
For this convention on the normalisation of the terms in the running coupling equations,
the beta-function coefficients read
\begin{align}
    \beta_0&=\frac{11C_A-2 n_f}{12\pi}
    \,,\quad
    \beta_1= \frac{17C_A^2-5 C_A n_f-3C_F n_f}{24\pi^2}
    \,,\quad \beta_{0,1}=-\frac{N^{(2)}_q}{8\pi^2}\,,
    \\            
    \beta_0' &= - \frac{N^{(2)}}{3\pi}
    \,,\hspace{1.3cm} 
    \beta_1'=- \frac{N^{(4)}}{4\pi^2}
    \,,\quad \hspace{3.05cm}
    \beta_{0,1}' = - \frac{C_F N_c N_q^{(2)}}{4\pi^2}\,,
\end{align}
where $n_f$ is the number of active quark flavours, $N^{(n)}_q \equiv \sum_q Q_q^n$,
and the sums in $N^{(n)}$ run over the active quark and charged-lepton flavours.
These beta-function coefficients, up to normalisation conventions,
can be found, for example, in~\cite{Bacchetta:2018dcq}. This system of coupled equations can be solved
numerically for a wide range of values of
$\mu$. However, for NLL accuracy it is sufficient to use an expansion in which
the reference couplings are small, $\alpha_s(Q^2),\,\alpha_{\QED}(Q^2)\ll 1$, while
the rescaled logarithms $t'=\alpha_\QED (Q^2) \beta_0' \ln \left(\mu^2 / Q^2\right)$ and
$t=\alpha_s (Q^2) \beta_0 \ln \left(\mu^2 / Q^2\right)$ are kept finite. Then this system of equations 
can be solved by retaining the first correction to the one-loop
running, giving, through NLL accuracy,
\logbook{e3bcda1606}{see
  logbook/2026-01-21-qed-implementation/alpha-mixed-running-check.nb
  for a check that these forms satisfy the differential equation}
\begin{align}
  \alpha_s(\mu^2)&
=\alpha_s(Q^2)\frac{1}{1+t}-
\alpha^2_s(Q^2)
\frac{\beta_1}{\beta_0}
\frac{\ln(1+t)}{(1+t)^2}
-
\alpha^2_s(Q^2)
\frac{\beta_{0,1}}{\beta'_0}
\frac{\ln(1+ t')}{(1+t)^2}\,,\label{eq:running-coupling-solution1}
\\
\alpha_\QED(\mu^2)&
=\alpha_\QED(Q^2)\frac{1}{1+t'}-
\alpha^2_\QED(Q^2)
\frac{\beta_1'}{\beta_0'}
\frac{\ln(1+t')}{(1+t')^2}
-
\alpha^2_\QED(Q^2)
\frac{\beta'_{0,1}}{\beta_0}
\frac{\ln(1+ t)}{(1+t')^2}\,.\label{eq:running-coupling-solution2}
\end{align}
This solution of the evolution equations uses a counting similar to that
used for event-shape resummation.
The solutions in Eqs.~\eqref{eq:running-coupling-solution1} and~\eqref{eq:running-coupling-solution2}
are therefore sufficient for NLL accuracy, as discussed in more detail in Sec.~\ref{sec:event-shapes}.
When massive particles are included, the beta-function coefficients depend
on the active fermion content for both the strong and QED couplings. To account for
this, we use a variable flavour number scheme (VFNS)~\cite{Buza:1996wv}. At the accuracy considered here,
the matching condition at a fermion mass threshold $m_h^2$ reduces to continuity of the couplings;
for QED, this reads
\begin{align}\label{eq:coupling-threshold-matching}
  \alpha_{\QED}^{(n_f+1)}(m_h^2)=\alpha_{\QED}^{(n_f)}(m_h^2)\,.
\end{align}

\section{Validation of logarithmic accuracy}
\label{sec:validation}

In this section, we validate the logarithmic structure of the interleaved QCD--QED shower
using four complementary all-order tests.
The Lund subjet multiplicity in Sec.~\ref{sec:multiplicity-integrated}
probes the nested soft-collinear evolution, including
running-coupling, hard-collinear and mixed QCD--QED branching effects.
We also investigate the Lund multiplicity differentially with respect to
angle in Sec.~\ref{sec:multiplicity-differential}, which isolates
soft, wide-angle photon radiation and tests the multipole correction
introduced in Eq.~\eqref{eq:multipole-correction}.
The global event shapes in Sec.~\ref{sec:event-shapes} probe the
combined Sudakov and multiple-emission structure, while the
fragmentation functions in Sec.~\ref{sec:fragmentation-functions} test
the collinear evolution of the shower against the numerical results
from HOPPET~\cite{Salam:2008qg,Karlberg:2025hxk}.

A general comment regarding logarithmic accuracy tests concerns the
choice of values for $\as$ and $\alphaQED$.
In the introduction we commented on a phenomenological counting where
$\alphaQED$ can be considered commensurate with $\as^2$.
However, for the purpose of accuracy tests where we scale $\as \to 0$,
applying $\alphaQED \sim \as^2$ would make it numerically challenging to
clearly identify the QED contribution.
Accordingly, throughout this section, we will take
$\alphaQED \sim \as$, so as to have confidence that we are genuinely
testing the QED effects and their interleaving with the QCD structure.%
\footnote{For non-global observables~\cite{Dasgupta:2001sh}, QED emission and
  splitting introduce no new single-logarithmic effects, other than the
  trivial exponentiation of the single-emission term in the Sudakov
  form factor.
  Accordingly we do not carry out a dedicated test of non-global logarithmic
  structure.
  Specifically, photons cannot radiate, so the $C_F C_A$ non-global
  term has no QED analogue.
  There would be non-trivial corrections at next-to-single-logarithmic
  accuracy, where a large angle soft photon to $q\bar q$ splitting
  would trigger a QCD cascade.
  That, as well as the QCD $g \to q\bar q$ and QED
  $\gamma \to \ell^+\ell^-$ splittings, would also lead to a subsequent
  change in the coherent QED emission pattern.
}

\subsection{Lund subjet multiplicity}\label{sec:multiplicity-integrated}
We begin our logarithmic accuracy tests by considering the Lund multiplicity~\cite{Medves:2022uii,Medves:2022ccw},
defined as the number of resolved Lund declusterings with transverse momentum above a cutoff
\(k_{t,\mathrm{cut}}\). Algorithmically, the event is reclustered with the Cambridge 
algorithm~\cite{Dokshitzer:1997in} with $y_\mathrm{cut} = 1$ and 
one counts the declusterings satisfying 
$\min (E_1, E_2) \sin\theta \equiv k_t >k_{t,\mathrm{cut}}$%
.\footnote{
  At NDL accuracy, the Lund and Cambridge multiplicities are
  equivalent to counting the number of branchings produced with shower $\kT >
  \ktcut$.
  In practice, we calculate multiplicity using the last method. 
}
The separation between the hard scale $Q$ and the infrared cutoff $k_{t,\mathrm{cut}}\ll Q$
gives rise to large logarithms $L = \ln\left( k_{t,\mathrm{cut}}/Q\right)$, which
need to be resummed to all orders. 
The resummation of this observable can be organised using double-logarithmic counting:
\begin{align}\label{eq:multiplicity-NDL-expansion}
  \notag \langle N(\alpha_s,\alpha_\mathrm{QED},L) \rangle
  &=
  h_{1,1}(\xi_s, \xi_\QED)
  \\
  &+\sqrt{\alpha_s}\,
   h_{2,1}(\xi_s, \xi_\QED)
  +\sqrt{\alpha_\mathrm{QED}}\,
   h_{1,2}(\xi_s,\xi_\QED)
  +\mathcal{O}(\NNDL)\,,
\end{align}
where we define $\xi_s = \alpha_s L^2$ and $\xi_\QED = \alpha_\mathrm{QED} L^2$ to generalise the  
QCD resummation series to interleaved QCD--QED. 
The quantity $h_{1,1}$ is the double-logarithmic (DL) term, while together $h_{1,2}$ and $h_{2,1}$ constitute the 
next-to-double logarithmic (NDL) terms in the expansion. 
In the joint theory of QCD--QED, Lund multiplicity at NDL is sensitive to the interleaving of QCD and 
QED. Thus this test serves as a benchmark of the shower's ability to correctly reproduce the non-trivial interplay of the 
two types of radiation. 

\begin{figure}[t]
    \begin{minipage}[t]{0.539\textwidth}
        \centering
        \includegraphics[page=1,width=1.0\linewidth]{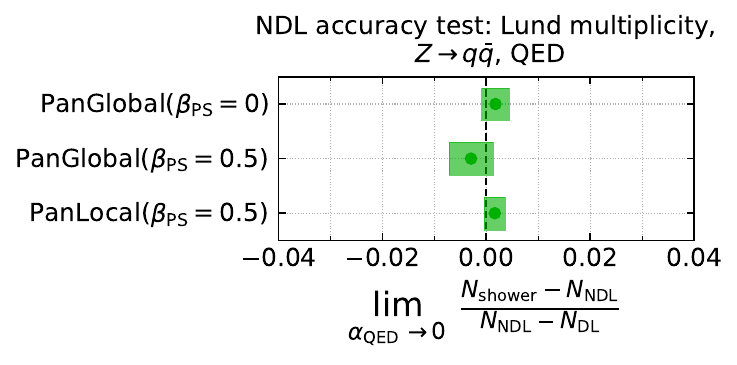}
    \end{minipage}%
    \begin{minipage}[t]{0.374\textwidth}
        \centering
        \includegraphics[page=2,width=1.0\linewidth]{plots/plot-mult-summary.pdf}
    \end{minipage}
    \caption{
      The result of the multiplicity NDL-accuracy test through the ratio defined in
      Eq.~\eqref{eq:definition-lund-multiplicity-ratio}, presented for the $Z \to q \bar{q}$ 
      process with QED radiation only (left panel) and both QCD and QED (right panel).
    }
    \label{fig:lund-multiplicity-global-NDL}
\end{figure}

To test NDL accuracy, we consider the limit in which $\alpha_s = \alpha_\mathrm{QED} = \alpha$ is small, while 
$\xi_s$ and $\xi_\QED$ are equal and fixed to be $\xi = 5$. We then compute the ratio
\begin{align}\label{eq:definition-lund-multiplicity-ratio}
  \frac{N_{\rm PS}-N_\NDL}{N_\NDL-N_\DL},
\end{align}
where $N_{\rm PS}$ is the multiplicity produced by the shower, while $N_\DL$ and $N_\NDL$ are the
analytic expressions including both QCD and QED emissions. These expressions and details of their
derivation are presented in Appendix~\ref{app:analytics-multiplicity}, building largely on the earlier
pure-QCD treatment in Refs.~\cite{Catani:1991pm, Dokshitzer:1997in, Medves:2022uii,Medves:2022ccw}.
We run the shower with eight equally spaced values of the
strong and QED couplings in the range $\sqrt{\alpha} \in [0.0025, 0.02]$
and use a polynomial fit to extract the $\alpha \to 0$ limit; in this limit, the
ratio in Eq.~\eqref{eq:definition-lund-multiplicity-ratio} should
vanish.
We take polynomials of degrees one to four, 
and use the Akaike information criterion (AIC)~\cite{Akaike:1974} to assign a relative weight to 
the fit for each of these degrees, adapting the extrapolation procedure of
Ref.~\cite{vanBeekveld:2026klt}.
The uncertainty on the extrapolated value is obtained by
combining in quadrature the statistical uncertainty from the fits and the
systematic uncertainty estimated from the AIC-weighted spread of the extrapolated
values across polynomial degrees.
The result is shown in Fig.~\ref{fig:lund-multiplicity-global-NDL} for the 
$Z\rightarrow q\qbar$ process. We observe that all showers are consistent
with the full-colour NDL expectation.

It is worth commenting that the multipole correction defined in 
Eq.~\eqref{eq:multipole-correction} is not required in order to obtain this
NDL-accurate result. 
For the initial $q\qbar$ system, the emission kernel in
Eq.~\eqref{eq:diff_em_prob_true} and the pairing expression in
Eq.~\eqref{eq:emission-kernel-pairs} coincide.
The dominant contribution with a photon or gluon splitting into a
charged fermion pair starts at NDL accuracy, with the charged fermion
pair collinear.
In the specific QED pairing that we have chosen, each new $f\bar f$
pair constitutes a new QED dipole.
If one takes Eq.~(\ref{eq:emission-kernel-pairs}) without its
enhancement factor, this will already reproduce the full radiation
pattern in the singular limits that are relevant for all further terms
that contribute at NDL accuracy.
Consequently, for dijet-initiated events, the Lund multiplicity at NDL is not sensitive to the
multipole correction introduced in Eq.~\eqref{eq:multipole-correction}. The simplest configuration 
sensitive to this is two non-collinear charged pairs.
In the next subsection, we consider such a configuration and investigate
the resulting differential multiplicity with respect to angle. 

\subsection{Multiplicity of soft, wide-angle photons}\label{sec:multiplicity-differential}

To highlight the effect of the multipole correction introduced in
Eq.~\eqref{eq:multipole-correction}, we consider two $\ell \bar{\ell}$ pairs arranged in a coplanar
`cross-shaped' configuration with perpendicular arms.
The multipole correction modifies only the soft, wide-angle radiation pattern,
leaving the collinear limit of the emission kernel unchanged. To isolate this region, we retain only
angular sectors separated from each initial lepton direction by more than the cutoff angle $\theta_{\rm cut}$, obeying
$\theta_{\rm cut}\gg k_{t,\mathrm{cut}}/Q$.
The first non-zero contribution to multiplicity within these regions involves 
NDL terms, $\alpha^n L^{2n-1}$;
as we consider radiation from a Born configuration of leptons, all contributions from QCD 
radiation enter beyond NDL%
.\footnote{
  Explicitly, the first QCD correction arises from a soft, wide-angle photon splitting to a quark-antiquark pair, which subsequently 
  emits a soft-and-collinear gluon. This contributes as $\sim \, (\alpha_\mathrm{QED} L)^2(\alpha_s L^2)$, corresponding to an NNDL term.
}

\begin{figure}[p]
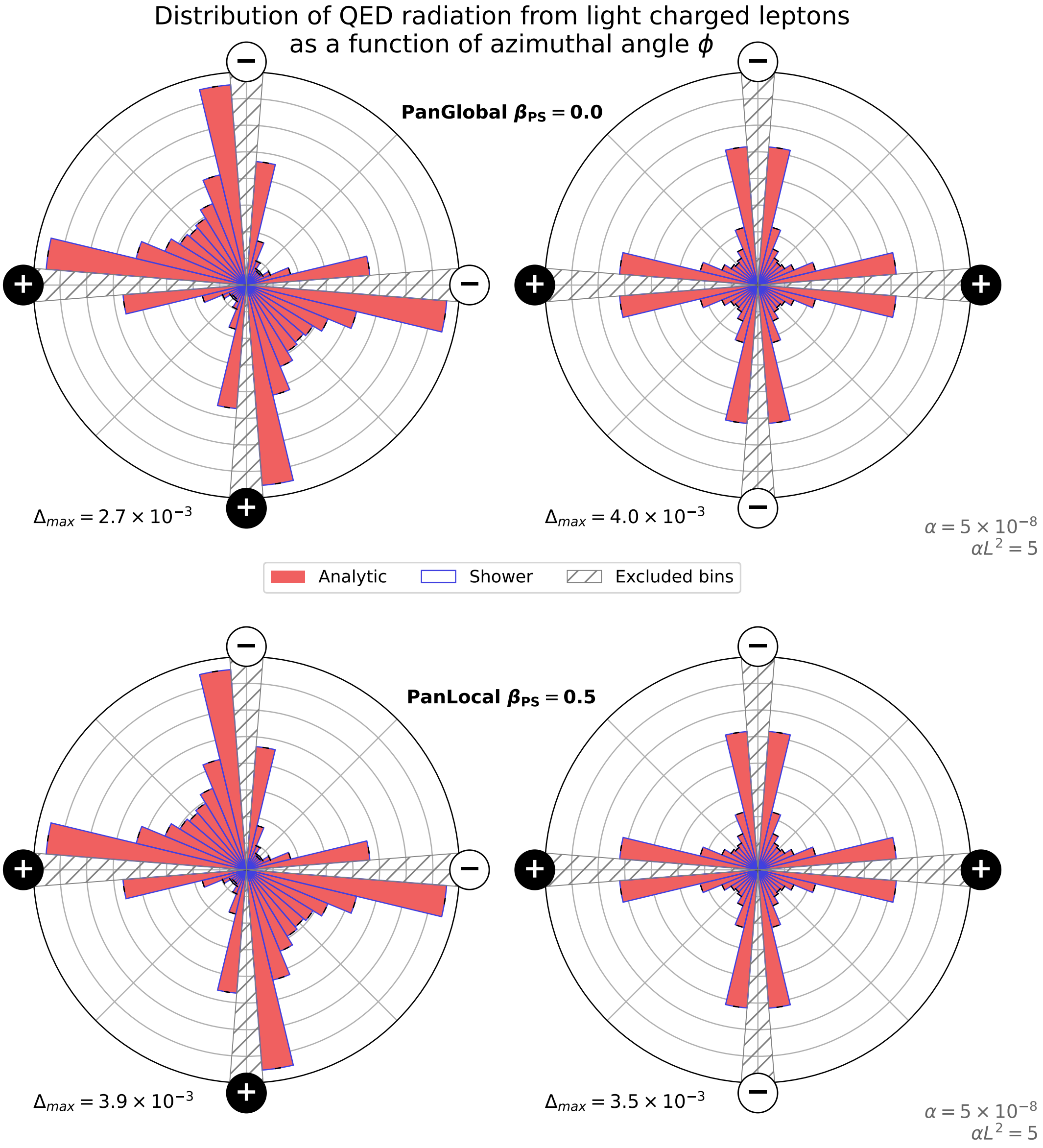

    \centering
    \begin{subfigure}{\textwidth}
      \centering
      \includegraphics[page=2,width=1.0\linewidth]{plots/soft-wide-angle-paper-plot.pdf}
    \end{subfigure}
    \begin{subfigure}{\textwidth}
      \centering
      \includegraphics[page=3,trim=0 0 0 14.47bp,clip,width=1.0\linewidth]{plots/soft-wide-angle-paper-plot.pdf}
    \end{subfigure}
    \caption{ 
      The multiplicity of soft, wide-angle QED radiation at NDL accuracy produced by the shower (radial axis) with respect to azimuthal angle $\phi$ 
      (polar axis), as 
      compared to the resummed analytic result given by Eqs.~\eqref{eq:multiplicity-QED-differential} and \eqref{eq:definition-bins}. 
      Each column corresponds to starting the shower from a different Born configuration of massless leptons, the charges of which are labelled  
      by the $+$ and $-$ symbols. This test is conducted for only QED
      radiation, with a very small 
      value of the coupling $\alphaQED = 5 \times 10^{-8}$ for fixed $\xi = \alphaQED L^2 = 5$ to extract the NDL term. 
      For each panel we quote $\Delta_\mathrm{max} = \max \left| (N_\mathrm{PS} - N_\mathrm{NDL})/ N_\mathrm{NDL}\right|$,
      the largest relative deviation of the shower from the analytic result.
      Bins containing collinear emissions are excluded.
    }
    \label{fig:lund-multiplicity-differential-NDL}
\end{figure}

We define a differential multiplicity corresponding to the Lund
multiplicity defined in the previous subsection, but now
restricted to a given solid angle.
The pure-QED contribution in this wide-angle region is
determined at NDL accuracy by the single-soft-photon emission kernel. The resulting photon
multiplicity density is
\begin{align}\label{eq:multiplicity-QED-differential}
  \frac{\dd N}{\dd\Omega_k}
  &= \frac{\alphaQED L}{4\pi^2}
  \sum_{a<b}Q_aQ_b
  \frac{2(1-\cos\theta_{ab})}
  {(1-\cos\theta_{ak})(1-\cos\theta_{bk})}\,,
\end{align}
where $Q_a$ is the charge of particle $a$, $\theta_{ab}$ is the opening angle between
particles $a$ and $b$, and the sum runs over all charged particles in the Born configuration.
Here $L=\ln(k_{t,\mathrm{cut}}/Q)<0$ arises from integrating over the soft-photon energy.
Dividing the detector sphere into bins, we obtain the differential photon multiplicity with respect to 
azimuthal angle $\phi$ as
\begin{align}\label{eq:definition-bins}
   \frac{\dd N}{\dd\phi_{k}}
  &= 
  \int_{-1}^{1}\dd \cos\theta\,
  \frac{\dd N}{\dd\Omega_k}\,.
\end{align}
The histogram bins have finite width in $\phi$ and are integrated over the
full range of the polar angle $\theta$, where the Born configuration lies in the $\theta = \pi/2$ plane. 
Sectors containing an initial lepton direction contain collinear radiation 
in the massless limit; we therefore exclude them and focus on the wide-angle pattern. 
\begin{figure}[t]
    \centering
    \includegraphics[page=1,width=1.0\linewidth]{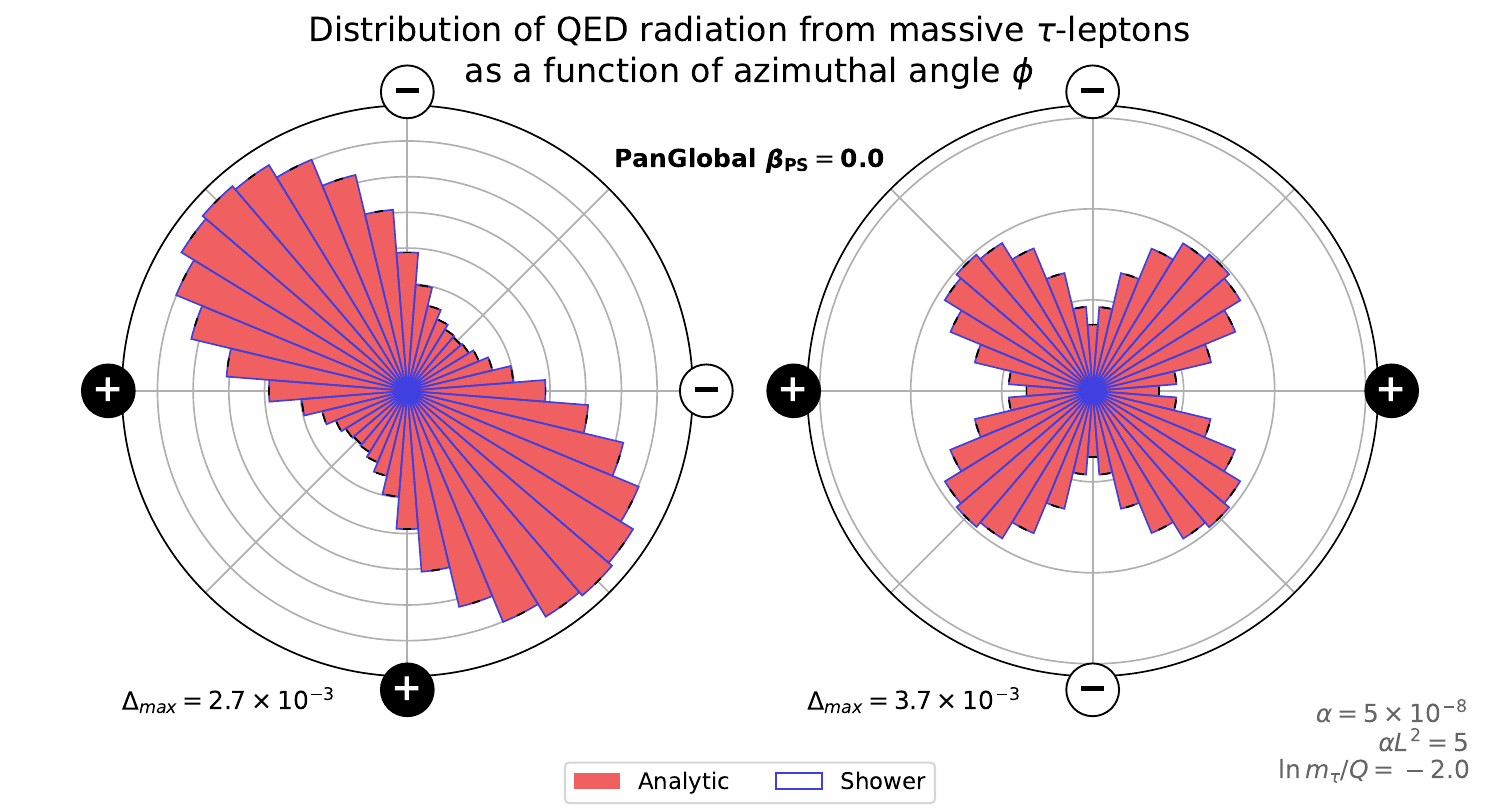}
    \caption{A similar test to that in Fig. \ref{fig:lund-multiplicity-differential-NDL}, conducted from 
             a Born configuration of $\tau$-leptons with masses $\ln \left( m_\tau / Q \right) = -2$. All other 
             parameters are the same as in Fig. \ref{fig:lund-multiplicity-differential-NDL}, 
             and the radial grid lines on both panels are drawn to the same scale. Note that there is no 
             need to exclude the bins containing collinear radiation
             when $m_\tau/Q$ is finite, since the associated dead cone 
             eliminates the collinear divergence. 
             }
    \label{fig:lund-multiplicity-differential-NDL-massive}
\end{figure}

We evaluate the shower for two Born arrangements of lepton charges around the event plane: alternating,
$\{+ - + -\}$, and grouped, $\{+ + - -\}$. We use a single, sufficiently small coupling,
$\alphaQED=5\times10^{-8}$, while keeping $\xi_{\rm QED}=\alphaQED
L^2=5$ finite, which renders higher logarithmic order terms
small.
Since the 
selected bins contain no soft-collinear region, their DL contribution vanishes and the NDL term can
be isolated through $N_{\rm PS}/\sqrt{\alphaQED}$. We compare this quantity with the analytic result 
$N /\sqrt{\alphaQED}$, obtained by integrating
Eq.~\eqref{eq:multiplicity-QED-differential} over each bin. The comparison is shown in
Fig.~\ref{fig:lund-multiplicity-differential-NDL}. 
For brevity we present only a subset of our results; all combinations of PanGlobal $\beta = 0$, $0.5$, 
PanLocal $\beta = 0.5$ and charge configurations have been validated against the analytic results.
\logbook{1e21c2771c9e}{The full results are given in Section. 4.2 of the 2026-03-16-qed-validation logbook.}

We also verify the multipole algorithm 
for massive particles, using an analogous test with four massive
leptons in the Born configuration.
These results are presented in Fig.~\ref{fig:lund-multiplicity-differential-NDL-massive}, and the 
corresponding analytic result is obtained by replacing the eikonal factor in Eq. (\ref{eq:multiplicity-QED-differential}) 
with its massive equivalent (i.e.\ the contents of the square brackets
in Eq. (\ref{eq:emission-kernel-pairs})).

\FloatBarrier
\subsection{Event shapes}\label{sec:event-shapes}
The event shapes considered here~\cite{Dasgupta:2020fwr,
  vanBeekveld:2025zjh} are global observables defined using the
Lund-plane~\cite{Andersson:1988gp,Dreyer:2018nbf}
representation of shower radiation.
We consider both the sum and the maximum of the transverse momenta
of declusterings in the primary Lund plane. To define these observables, we cluster the entire event
into exactly two jets using the Cambridge--Aachen algorithm and compute
\begin{align}
  S_b^{(2)} = \sum_{j\in {\rm decl.}} k_{t,j}e^{-b|\eta_j|},\qquad
  M_b^{(2)} = \underset{j\in {\rm decl.}}{\rm max}\,\,k_{t,j}e^{-b|\eta_j|}\,,
\end{align}
where the superscript refers to the initial 2-jet configuration. As in the case of subjet multiplicity,
the separation between the hard scale $Q$ and the observable value $v\ll Q$ gives
rise to large logarithms $L = \ln(v/Q)$, which require resummation to all orders.
For these observables, logarithmic accuracy is organised in the exponent of the cumulative
distribution~\cite{Catani:1992ua}. Accounting for both running couplings, we write
\begin{align}\label{eq:NLL-event-shapes-definition}
\Sigma(\alpha, L) &= \exp\Big[ L\,g_1(\alpha_s L, \alphaQED L) 
+g_2(\alpha_s L, \alphaQED L)+ \mathcal{O}(\rm NNLL) \Big]\,,
\end{align}
where $\Sigma$ is the fraction of the events where the observable is smaller than $v=Qe^L$.

The general approach to resumming suitable event-shape observables to NLL accuracy in pure QCD
is discussed in Refs.~\cite{Banfi:2004yd,Banfi:2001bz}.
At NLL, the cumulative distribution takes the generic form
\begin{align}\label{eq:event-shapes-NLL-radiator}
  \ln\Sigma^{\rm NLL}(v) = -R^{\rm NLL}(v)+\ln \mathcal{F}(R')\,,
  \qquad
  R' \equiv -\frac{d R(v)}{d\ln v},
\end{align}
where the radiator $R(v)$ collects the virtual and unresolved
single-emission contributions, while $\mathcal{F}$ encodes the
observable's non-trivial dependence on multiple resolved emissions.
When both QCD and QED radiation are included, one might expect their interleaving to modify
Eq.~\eqref{eq:event-shapes-NLL-radiator}. At NLL, however, the soft-collinear QCD and QED
emission probabilities are independent.
The corresponding no-emission probabilities therefore factorise, so
that their contributions to the total radiator are additive:
\begin{align}
  R^{\rm NLL}(v) = R^{\rm NLL}_{\rm QCD}(v)+R^{\rm NLL}_{\QED}(v)\,,
\end{align}
where the QED radiator is related to the QCD
one (see e.g.\ \cite{Banfi:2004yd}) through an abelianisation map.
Thus, the 
interleaving of the two types of radiation is incorporated through the sum of their respective
emission rates, while the observable dependence associated with multiple emissions remains encoded
in the correction factor $\mathcal{F}$ in Eq.~\eqref{eq:event-shapes-NLL-radiator}.

To test NLL accuracy, we express the result in terms of
$\lambda_s = \alpha_s\ln(v/Q)$ and $\lambda_{\rm QED}=\alpha_{\rm QED}\ln(v/Q)$. We set
$\lambda_s = \lambda_{\rm QED} \equiv \lambda=-0.5$ and take the limit of the common coupling
$\alpha_s = \alpha_{\rm QED} \equiv \alpha$ to zero. At NLL, the shower must correctly include the two-loop
running of both couplings, including the mixed QCD--QED contributions, introduced in Eqs.~\eqref{eq:running-couplings1}, \eqref{eq:running-couplings2}
and use the corresponding $K_{\rm CMW}$ effective-coupling correction for both
gluon and photon emission~\cite{Catani:1990rr,Catani:2019rvy}.
\begin{figure}[t]
    \centering
    \includegraphics[page=1,width=1.0\linewidth]{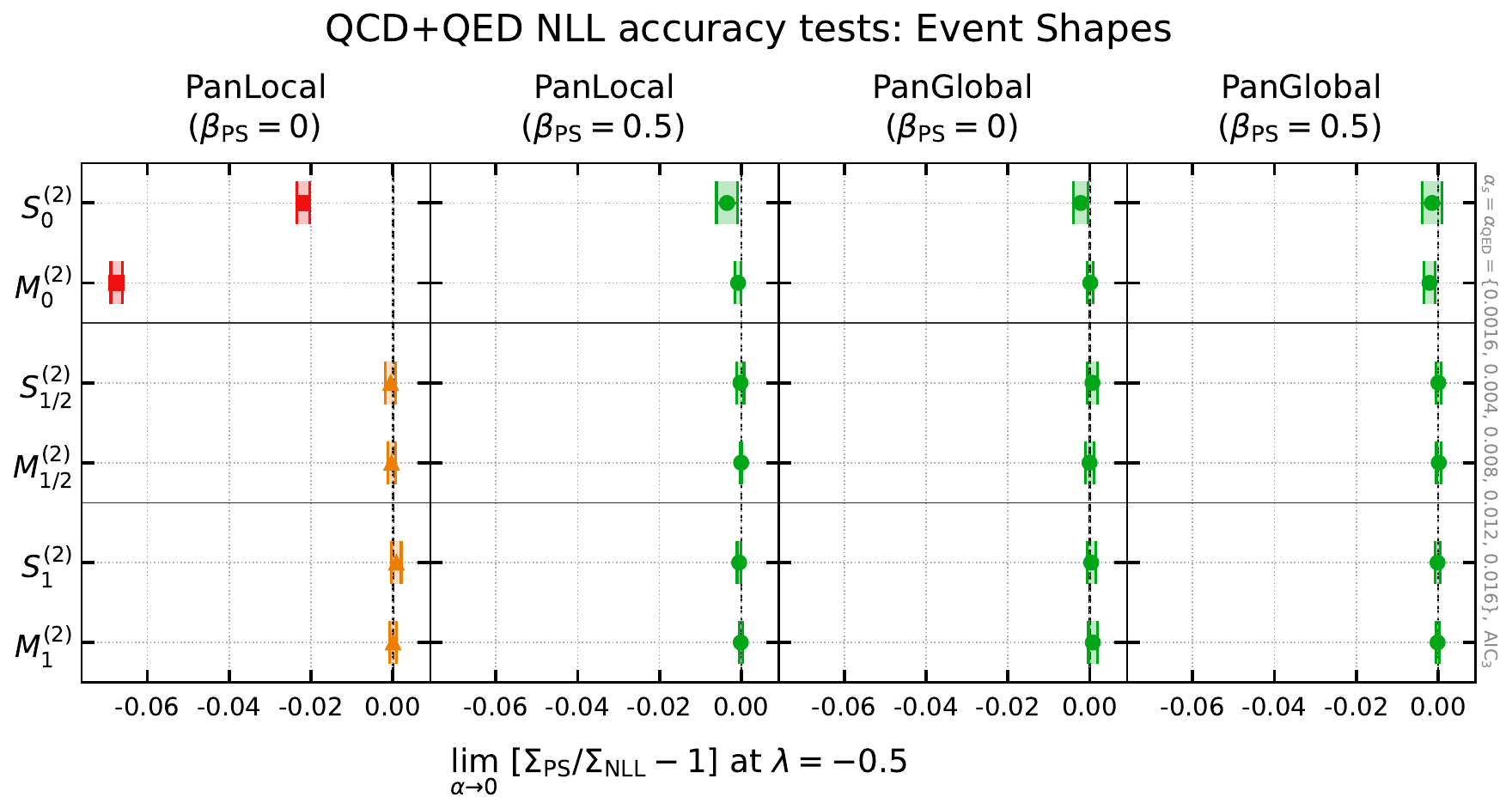}
    \caption{%
    Summary of the relative difference 
    between the QCD+QED parton-shower predictions for the
    event-shape cumulative distributions and their analytic NLL predictions,
    as defined
    in Eq.~\eqref{eq:definition-event-shapes-ratio} and extrapolated to
    $\alpha\to0$ at fixed $\lambda=-0.5$, for various PanScales shower
    configurations. Green points indicate agreement with the analytic NLL predictions,
    while red points indicate deviations exceeding $5\sigma$. 
    Amber points indicate that there is a known mode of failure in NLL
    terms at some given fixed order, but that this is masked at all
    orders (cf.\ Ref.~\cite{Dasgupta:2020fwr}).  }
    \label{fig:all-showers-event-shapes}
\end{figure}

In our analysis, we study the relative difference
\begin{align}\label{eq:definition-event-shapes-ratio}
  \frac{\Sigma^{\text{PS}}(\lambda, \alpha)-\Sigma^{\text{NLL}}(\lambda, \alpha)}{\Sigma^{\text{NLL}}(\lambda, \alpha)}\,,
\end{align}
for a sequence of decreasing values of $\alpha$, isolating the NLL contributions in the limit $\alpha\to0$.
We carry out runs using $\alpha \in \{0.016,0.012, 0.008,0.004,
0.0016\}$ and use AIC-based extrapolation for the $\alpha\to0$  limit.
In Fig.~\ref{fig:all-showers-event-shapes}, we show the extrapolated relative difference in
Eq.~\eqref{eq:definition-event-shapes-ratio} for $M_b^{(2)}$ and $S_b^{(2)}$ with
$b=0,\,0.5,\,1$, using both the PanLocal and PanGlobal showers for $\gamma^*\to u\bar u$. The uncertainty is
obtained by propagating the statistical uncertainties through the extrapolation. Subleading-$N_c$
corrections are included using the $\NODS$ method~\cite{Hamilton:2020rcu}.
The techniques used to perform
such tests at parton-shower level are discussed in detail in Ref.~\cite{vanBeekveld:2023ivn} and are
adapted here to interleaved QCD and QED radiation. The relative difference converges to zero for
PanGlobal with $\betaps = 0,\,0.5$, and PanLocal with
$\betaps = 0.5$, consistent with NLL accuracy for these observables
after the introduction of QED emissions.%
\footnote{The tests performed here include the multipole
  correction described in Sec.~\ref{sec:multipole_algorithm}.
  We have also run these tests with the approximate pairing expression
  without the multipole correction, i.e.\
  Eq.~\eqref{eq:emission-kernel-pairs} scaled by $1/n$.
  We find that it also reproduces NLL accuracy for the event shapes
  discussed in this section.
  This is as expected since, with our choice of pairings, angular
  ordering ensures that the multipole effects only appear at orders
  that are beyond NLL.
}

\subsection{Fragmentation functions}\label{sec:fragmentation-functions}

One test of a parton shower's accuracy is its ability to reproduce fragmentation 
functions (FFs) to a certain resummed accuracy. The partonic fragmentation functions $D_i^j(x,\mu^2)$ 
are defined to be the probability of finding a particle of flavour $j$ resulting from the 
fragmentation of a particle of flavour $i$ with light-cone momentum fraction $x$ of the original particle's momentum, at a
factorisation scale $\mu^2$. These partonic FFs are distinct from the more commonly used \textit{hadronic} fragmentation functions $D^h_i(x)$,
which encode the probability of observing a hadron $h$ resulting from the fragmentation of a 
parton $i$. Their calculation requires non-perturbative inputs, while the partonic functions $D_i^j$
may be calculated perturbatively from first principles.

Fragmentation functions evolve according to the timelike DGLAP equation, whose kernel 
is the matrix of timelike splitting functions.
At leading order (LO) for the splitting kernel, whose iteration
generates the single-logarithmic (SL) terms $\alpha^n L^n$,
the timelike splitting functions are simply 
the transpose of their spacelike counterparts. Thus the timelike DGLAP equation reads
\begin{equation}
  \label{eq:timelike_dglap}
  \frac{
    \partial D_i^j(x, \mu^2)
  }{
    \partial \ln \mu^2
  }
  =
  \sum_{k}
  \int_x^1
  \frac{\dd z}{z}
  P_{ki} \left( \frac{x}{z}, \mu^2 \right)
  D_k^j\left(z, \mu^2\right)\,,
\end{equation}
where $P_{ij}$ are the spacelike splitting functions to LO in QCD and QED, defined as 
\begin{equation}
  \label{eq:dglap_splitting_functions}
  P_{ij}\left( z, \mu^2 \right) = \alpha_s(\mu^2) P_{ij}^{(1,0)}(z) + \alpha_{\QED}(\mu^2) P_{ij}^{(0,1)}(z)\,.
\end{equation}
To model a parton shower with a centre-of-mass energy $Q$, upon which we have imposed a transverse 
momentum cutoff $k_{t,\mathrm{cut}}$, we evolve the $\delta$-function initial condition
\begin{equation}
  \label{eq:dglap_initial_condition}
  D_i^j \left( x,k_{t,\mathrm{cut}}^2 \right) 
  = 
  \delta_i^j \delta(1-x)\, , 
\end{equation}
from an initial scale $\mu = k_{t,\mathrm{cut}}$ up to a final scale $\mu = Q$. 
The initial condition corresponds to the fact that at transverse momenta below $\mu = k_{t,\mathrm{cut}}$, particles in the parton shower 
may not branch further. 
The fragmentation functions may be connected to the output of the shower via 
\begin{equation}
  \frac{1}{\sigma_0} \frac{\dd \sigma^j}{\dd x}
  =
  F^j\left(x, Q^2\right)
  \equiv
  \sum_i \int_x^1 \frac{\dd z}{z} C_i(z) D_i^j\left(\frac{x}{z}, Q^2\right)\,,
\end{equation}
where $1/\sigma_0 \, \dd \sigma^j/\dd x$ 
is the inclusive distribution of particles of flavour $j$, differentially with respect to the particle's energy fraction 
$x = 2E_j/\sqrt{s}$ of the centre-of-mass energy. The function $C_i$ encodes information about the starting shower configuration 
at $\mu = Q$. At LO in $Z \to d \bar{d}$, the configuration we test, $C_d(z) = C_{\bar{d}}(z) = \delta(1-z)$ with 
all other $C_i(z)$ vanishing.
To enhance the QED and mixed QCD--QED corrections we run the shower with 
$\alpha_s = \alphaQED = \alpha$, and to render all terms beyond the SL  
contribution negligible 
we pick a small value of the running couplings $\alpha = 5 \times 10^{-7}$ with the cutoff chosen such that $L = \ln(\ktcut/Q) = -10^6$. 
\enlargethispage{2\baselineskip}
\begin{figure}[t]
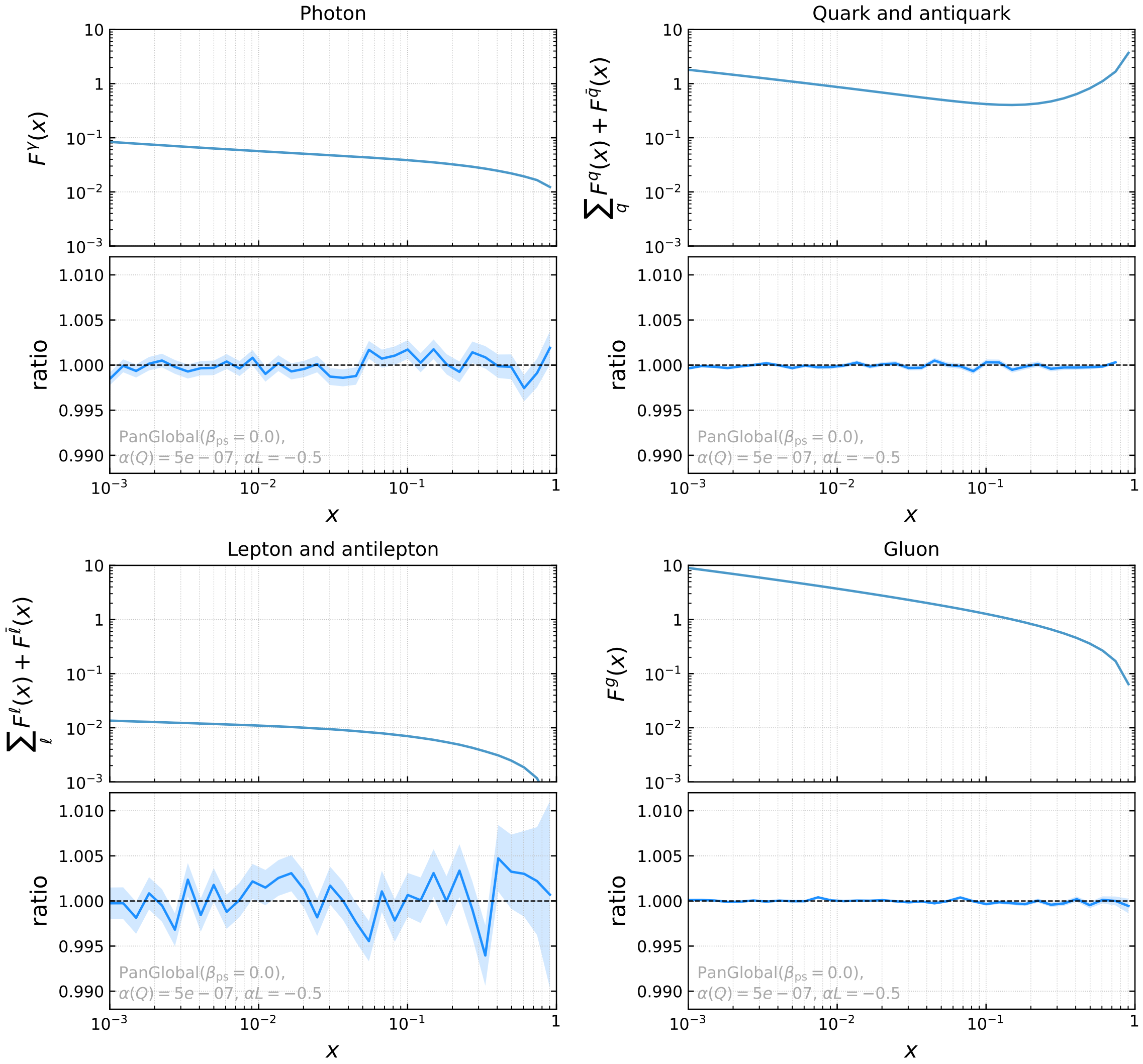

    \centering
    \begin{subfigure}{0.495\textwidth}
      \centering
      \includegraphics[page=7,width=1.0\linewidth]{plots/fragmentation-function-paper-plot.pdf}
    \end{subfigure}
    \begin{subfigure}{0.495\textwidth}
      \centering
      \includegraphics[page=8,width=1.0\linewidth]{plots/fragmentation-function-paper-plot.pdf}
    \end{subfigure}
    \begin{subfigure}{0.495\textwidth}
      \centering
      \includegraphics[page=9,width=1.0\linewidth]{plots/fragmentation-function-paper-plot.pdf}
    \end{subfigure}
    \begin{subfigure}{0.495\textwidth}
      \centering
      \includegraphics[page=10,width=1.0\linewidth]{plots/fragmentation-function-paper-plot.pdf}
    \end{subfigure}
    \caption{ 
      Ratio of shower fragmentation function results in QCD and QED to results obtained from DGLAP evolution, for 
      the PanGlobal shower with $\beta = 0$. The DGLAP evolution result is given by 
      HOPPET, as a function of $x = 2E_i/Q$. We begin the shower from the process 
      $Z \to d \bar{d}$ at $\sqrt{s} = Q$ and use the transverse-momentum cutoff $k_{t, \mathrm{cut}}$. 
      Each panel depicts results for a different flavour: 
      $\{\gamma, \, q + \qbar,\, \ell + \bar{\ell},\, g\}$ left-to-right, top-to-bottom 
      respectively. We choose $\lambda \equiv \alpha L = -0.5$, and take 
      $\alpha  = 5 \times 10^{-7}$ in the shower.
    }
    \label{fig:fragmentation-function-plots-pg00}
\end{figure}
\begin{figure}[t]
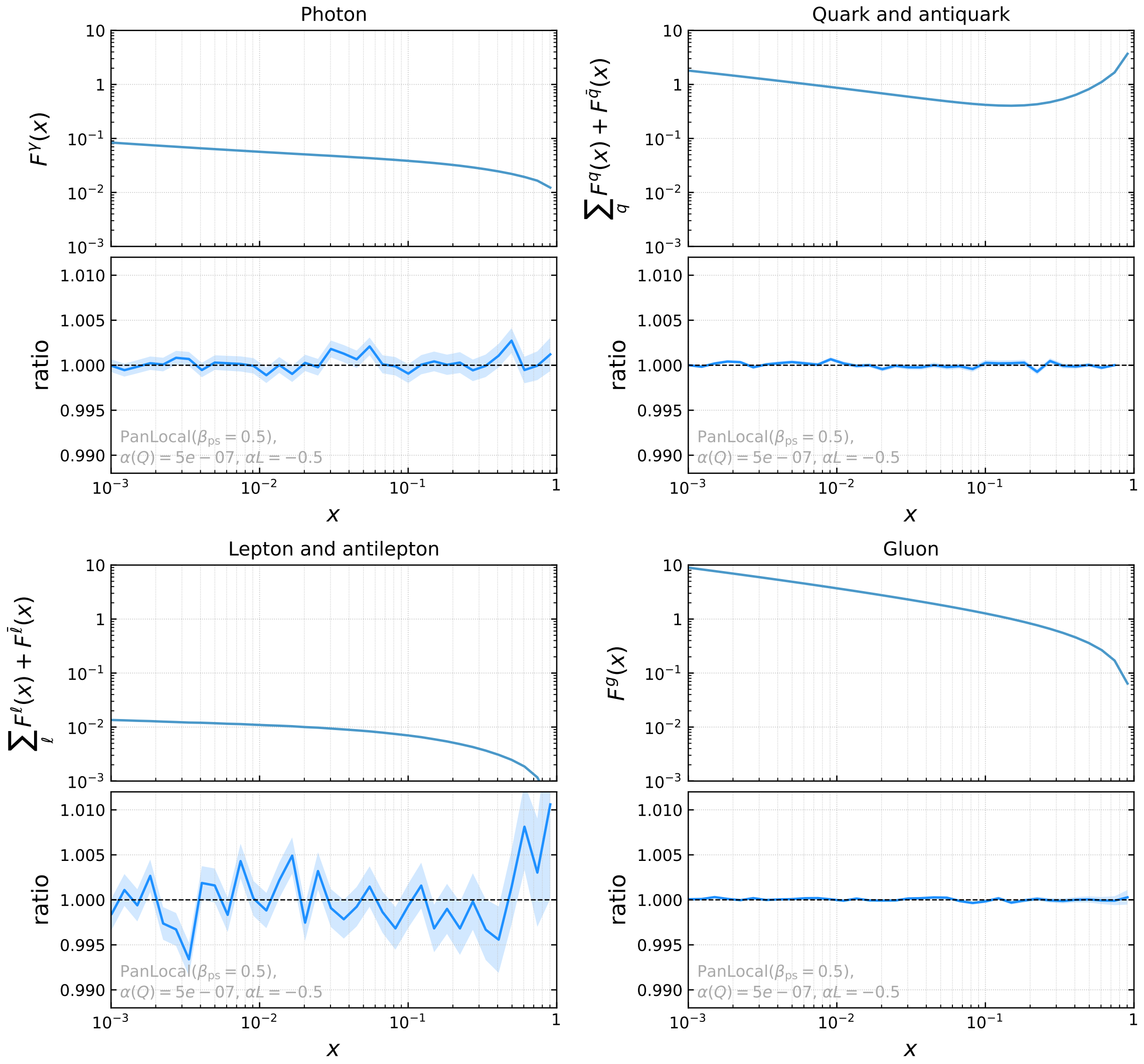

    \centering
    \begin{subfigure}{0.495\textwidth}
      \centering
      \includegraphics[page=11,width=1.0\linewidth]{plots/fragmentation-function-paper-plot.pdf}
    \end{subfigure}
    \begin{subfigure}{0.495\textwidth}
      \centering
      \includegraphics[page=12,width=1.0\linewidth]{plots/fragmentation-function-paper-plot.pdf}
    \end{subfigure}
    \begin{subfigure}{0.495\textwidth}
      \centering
      \includegraphics[page=13,width=1.0\linewidth]{plots/fragmentation-function-paper-plot.pdf}
    \end{subfigure}
    \begin{subfigure}{0.495\textwidth}
      \centering
      \includegraphics[page=14,width=1.0\linewidth]{plots/fragmentation-function-paper-plot.pdf}
    \end{subfigure}
    \caption{ 
      Ratio of fragmentation function results in QCD and QED for the 
      PanLocal shower with $\beta = 0.5$. The setup is otherwise the same 
      as for the results pictured in Fig.~\ref{fig:fragmentation-function-plots-pg00}.
    }
    \label{fig:fragmentation-function-plots-pl05}
\end{figure}

Analogously to the PDF tests performed in Ref.~\cite{vanBeekveld:2022ukn}, 
we compare the shower against LO DGLAP evolution generated using HOPPET~\cite{Salam:2008qg,Karlberg:2025hxk}. 
This amounts to numerically 
solving Eq.~\eqref{eq:timelike_dglap} with the splitting functions Eq.~\eqref{eq:dglap_splitting_functions}, 
and provides a result which is purely SL: $F^j(x, Q^2)$ depends on $\alpha$ and $L$ only through their product $\alpha L$. 
Thus, we are free to choose in HOPPET any values of $\alpha$ and $\ktcut$ such that $\alpha L = -0.5$, so as 
to match the shower (we choose $\alpha = 0.1$).
We approximate the delta function initial condition Eq.~\eqref{eq:dglap_initial_condition} in HOPPET's nested-grid system by 
setting only the point at $x = 1$ to be non-zero in each grid, normalised 
appropriately such that the interpolated function integrates to 1. 
To perform the QCD--QED evolution using HOPPET's existing timelike QCD evolution framework, 
we have implemented the LO timelike QED splitting functions in HOPPET. 
We verify that this reproduces the fragmentation function sum rules.%
\footnote{
  In other words, the sum rules for conservation of momentum
  $
    \sum_j \int_0^1 \dd x \, x \, D_i^j(x, \mu^2) = 1
  $,
  and flavour
  $
    \int_0^1 \dd x \left[ D_i^{q}(x,\mu^2) - D_i^{\qbar}(x,\mu^2) \right] = \delta_{i q} - \delta_{i \qbar}
  $, which hold given the delta function initial condition, Eq.~\eqref{eq:dglap_initial_condition}. 
}
The results of comparing HOPPET against the equivalent shower output are given in 
Figs.~\ref{fig:fragmentation-function-plots-pg00}~and~\ref{fig:fragmentation-function-plots-pl05} 
for PanGlobal $\beta = 0$ and PanLocal $\beta = 0.5$ respectively.%
\logbook{1e21c2771c9e}{See section 6.4 of the 2026-03-16-qed-validation logbook for plots of all shower, beta, QCD enabled/disabled, etc.}
\FloatBarrier
\section{Compatibility with existing PanScales features}
\label{sec:maintaining-panscales-features}
\paragraph{Quark and lepton masses.}
\label{sec:masses}
The PanScales showers have been formulated to achieve NLL accuracy for event shapes in the presence 
of massive quarks~\cite{vanBeekveld:2026wnj}. As part of the present work, we have extended this functionality
to QED radiation with massive kinematics. In this section we present
the required ingredients and discuss the validation of this extension.
We make use of the existing massive PanScales kinematic maps together
with our new QED dipole
prescription discussed in Sec.~\ref{sec:implementation}. It is straightforward to obtain the QED analogues of the
branching probabilities for PanLocal and PanGlobal introduced in Ref.~\cite{vanBeekveld:2026wnj} by replacing
the colour factors with their QED analogues. 
Below we discuss the tests used to validate the QED shower with massive particles against known results. 

\begin{figure}[t]
    \centering
    \includegraphics[page=1,width=0.5786\linewidth]{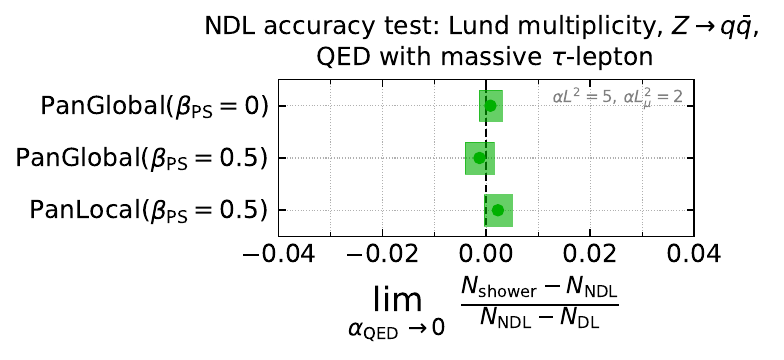}
    \caption{
      The results of testing the logarithmic accuracy of the shower in pure QED with only the 
      $\tau$-lepton massive. We take $\alphaQED L^2 = 5$ and $\alphaQED L_\mu^2 = 2$ fixed, with $L_\mu = \ln(m_\tau / Q)$. 
      We extrapolate $\alphaQED \to 0$ after running the shower at 
      eight evenly spaced values of $\sqrt{\alphaQED} \in [0.0025, 0.02]$. 
    }
    \label{fig:lund-multiplicity-global-NDL-massive}
\end{figure}

We begin by testing the single-emission matrix element for photon radiation from
massive quarks, analogously to the test performed in Ref.~\cite{vanBeekveld:2026wnj}.
We compare the density of photon emissions in the Lund plane arising from the process
$Z \to q\bar{q}\gamma$ with the analytic result. We find our results to be identical to those in the
right panel of Fig.~3 of Ref.~\cite{vanBeekveld:2026wnj}; this is expected because
the corresponding QED and QCD matrix elements differ only by an overall prefactor, which cancels
in the ratio of the shower prediction to the analytic result.%
\logbook{1e21c2771c9e}{See section 7 of the 2026-03-16-qed-validation logbook for these plots.}

We have also validated the shower's ability to reproduce NDL multiplicity in a 
$Z \to q\bar{q}$ process, starting with a massless $q\qbar$ pair and
setting $\alpha_s = 0$.
For simplicity, we work in a setup with a single
heavy fermion flavour, the $\tau$-lepton, of mass $m_\tau$.
The massive effects originate from
the running of the QED coupling across the mass threshold, and from 
a potential photon splitting into a heavy fermion pair.
We compare to analytic results obtained from the 
QCD equivalents, given in Appendix B of Ref.~\cite{vanBeekveld:2026wnj}. We define a second logarithmic 
scale $L_\mu = \ln(m_\tau / Q)$, and fix $\alphaQED L^2 = 5$ and $\alphaQED L_\mu^2 = 2$. Then, we  
extrapolate $\alphaQED \to 0$ using eight evenly spaced values of $\sqrt{\alphaQED} \in [0.0025, 0.02]$. 
The results are presented in 
Fig.~\ref{fig:lund-multiplicity-global-NDL-massive}, showing  
agreement between the shower implementation and the theoretical prediction
at NDL accuracy.

\paragraph{3-jet matching.}

It is well established that the event-shape resummation series organised
in terms of leading-logarithmic counting, given in Eq.~\eqref{eq:NLL-event-shapes-definition}, can be reorganised
into a double-logarithmic perturbative series, as for Lund multiplicity~\cite{Catani:1992ua}.
However, to achieve
NNDL accuracy, the expansion in Eq.~\eqref{eq:NLL-event-shapes-definition}
must be supplemented as follows:
\begin{align}\label{eq:NNDL-event-shapes-matching}
\notag\Sigma(\alpha, L) &= \left(1+\frac{\alpha_s}{2\pi}C_1^{\rm QCD}+\frac{\alpha_{\QED}}{2\pi}C_1^{\rm QED}
+\dots \right)
\\
&\times \exp\Big[L\, g_1(\alpha_s L, \alphaQED L) 
+g_2(\alpha_s L, \alphaQED L)+\dots  \Big]\,,
\end{align}
where the two correction terms in parentheses account for matching the shower to the exact next-to-leading-order (NLO)
result. Reproducing the coefficients
$C_1^{\rm QCD}$ and $C_1^{\rm QED}$, together with NLL accuracy,
is sufficient to achieve NNDL accuracy~\cite{Catani:1992ua} for the same observable.

Approaches to matching in the
pure QCD shower in PanScales are discussed in Refs.~\cite{vanBeekveld:2025lpz,Hamilton:2023dwb}.
To correctly reproduce the fixed-order result at NLO, we adopt multiplicative matching,
which modifies the differential distribution of the first emission according to
\begin{align}\label{eq:mult-matching}
\dd\sigma_{\rm mult} = \bar{B}(\Phi_B) \left[S(v^\ps) \times \frac{R_{\ps}(\Phi)}{B_0(\Phi_B)}
 \times \frac{R(\Phi)}{R_{\ps}(\Phi)} \dd\Phi \right] \times I_{\ps}(v^\ps,\Phi)\,,
\end{align}
where $\Phi$ is the full three-particle phase space, $\Phi_B$ is the Born phase space,
$R$ is the real matrix element, $B_0$ is the Born matrix element and $\bar B$ is the NLO
normalisation factor. The Sudakov factor $S(v^{\ps})$ reads 
\begin{align}
  S(v^{\ps}) = \exp\left[-\int_{v>v^{\ps}} \frac{R(\Phi)}{B_0(\Phi_B)}\dd\Phi_{\rm rad} \right]\,,
\end{align}
with the radiation phase space defined by $\dd \Phi = \dd \Phi_{B} \dd \Phi_{\rm rad}$, and $v^{\ps}$ denoting the
value of the shower ordering variable. The factor $I_{\ps}$ represents the subsequent shower evolution
after the first-emission correction. The parton-shower matrix element $R_{\ps}$ for a
photon emission can be extracted from Eq.~\eqref{eq:photon_emission_rate_shower} 
and has the same soft and collinear singularities as $R$. 

The novelty introduced in the matched interleaved QED shower is the
competition of gluon and photon emissions, 
which should both be matched.
In the shower, for
a single particle emission from the initial system, these 
contributions are additive at the level of the real matrix element, $R = R^{\rm QCD}+R^{\QED}$.
In the analytic prediction, the coefficients $C_1^{\rm QCD}$ and $C_1^{\rm QED}$ in expansion~\eqref{eq:NNDL-event-shapes-matching} depend on the 
observable considered and are known analytically for the pure-QCD case (see their summary in~\cite{Hamilton:2023dwb})
and can be used to extract the QED results, exploiting the abelianisation map.

The overall normalisation $\bar B$ cancels in the normalised cumulative
distribution in Eq.~\eqref{eq:NNDL-event-shapes-matching}.
Achieving NNDL accuracy therefore requires the real-emission part of
NLO matching, implemented in a way that preserves the shower's NLL
accuracy.
For this reason, our implementation matches
the real-emission matrix element for the first emission
in the interleaved shower, whether it is a gluon or a photon, while leaving the overall normalisation unchanged.
Subsequent emissions are generated by the ordinary interleaved shower.
We have validated this QED matching implementation for both the
PanLocal and PanGlobal showers, confirming NNDL accuracy for the event
shapes considered in Sec.~\ref{sec:event-shapes}.
\logbook{83d27a2f06}{See the plots in section 5.2 of logbook/2026-03-16-qed-validation}

\paragraph{Spin correlations.}
Spin correlations arise because the polarisation states produced in
one branching influence subsequent branchings, 
generating correlations between their splitting planes, both within
and between jets.
Parton showers must retain
this spin information to reproduce the correct azimuthal
distributions, and algorithms to achieve this were first proposed in Refs.~\cite{COLLINS1988794, KNOWLES1988767}.
Implementations and adaptations of these algorithms
can be shown to achieve NLL accuracy for spin-sensitive
observables~\cite{Karlberg:2021kwr,Hamilton:2021dyz}.
In this section we validate 
the extension of spin correlations in PanScales to QED radiation at
fixed order $\mathcal{O}(\alpha_{\QED}^2)$,  
following tests established in earlier PanScales works~\cite{Karlberg:2021kwr,Hamilton:2021dyz,vanBeekveld:2026wnj}.

We consider the standard processes $q\to q g (g\to q'\qbar')$ and $q\to q g (g\to gg)$, now
supplemented by the QED process $q\to q \gamma (\gamma\to q'\qbar')$. The polarisation of the intermediate gluon or photon
induces a nontrivial correlation between the planes of two successive
branchings, whose relative angle is denoted by $\Delta\psi$. The differential cross section in the quasi-collinear
limit takes the form
\begin{align}\label{eq:spin-correlation-cross-section}
  \frac{\dd \sigma}{\dd \Delta\psi} \propto a_0\left(1+\frac{a_2}{a_0} \cos\left(2\Delta\psi\right)\right)\,.
\end{align}

For our tests, we focus on intra-jet correlations,
measuring the angle between the planes of two 
successive branchings within a single jet. The coefficient $a_2/a_0$ in Eq.~\eqref{eq:spin-correlation-cross-section}
depends on the particle spins, splitting kinematics and masses, while the overall colour and coupling
factors enter the prefactor $a_0$. Thus, for the same kinematics and masses, $a_2/a_0$ in the photon-mediated process
is identical to that for $q\to q g (g\to q'\qbar')$. We validate the
spin-correlation algorithm (see the original work~\cite{Karlberg:2021kwr}), extended to include QED emissions, against the
analytic result for massive quarks and leptons (see~\cite{Richardson:2018pvo,vanBeekveld:2026wnj}).
We confirm that the massive shower for $q\to q \gamma (\gamma\to q'\qbar')$
reproduces the same spin-correlation patterns as the upper set of panels in Fig.~7 of Ref.~\cite{vanBeekveld:2026wnj}
for the corresponding masses and kinematics, as expected from the equality of the normalised spin correlations.%
\logbook{1e21c2771c9e}{See section 8 of the 2026-03-16-qed-validation logbook for this plot.}

\section{Phenomenological impact}
\label{sec:pheno}

\begin{figure}[t]
    \centering
    \begin{subfigure}{0.3319\textwidth}
      \centering
      \includegraphics[page=1,width=1.0\linewidth]{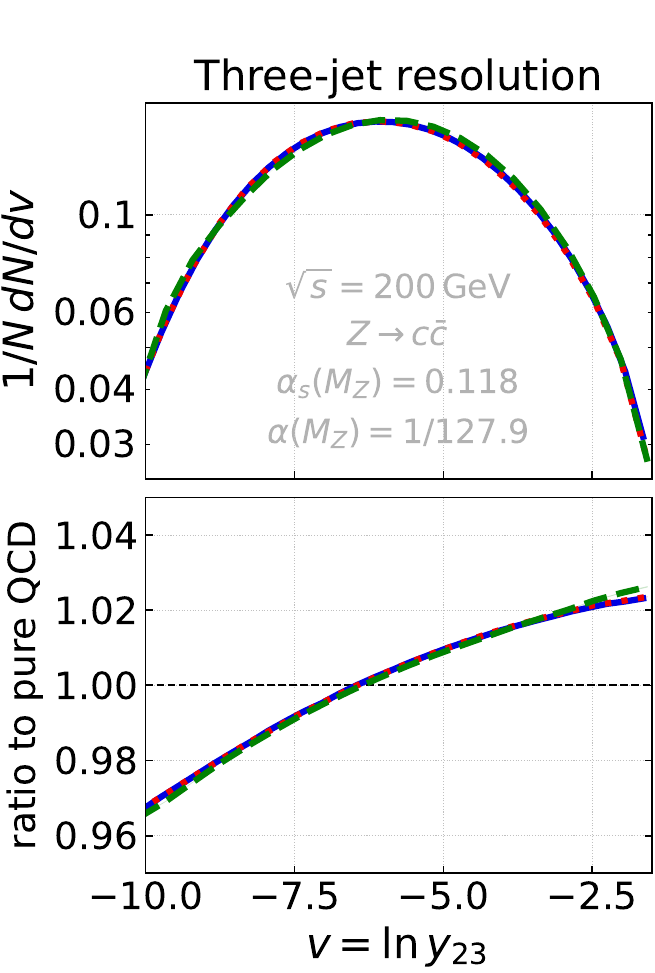}
    \end{subfigure}
    \begin{subfigure}{0.3233\textwidth}
      \centering
      \includegraphics[page=2,width=1.0\linewidth]{plots/plot-pheno-paper.pdf}
    \end{subfigure}
    \begin{subfigure}{0.3149\textwidth}
      \centering
      \includegraphics[page=3,width=1.0\linewidth]{plots/plot-pheno-paper.pdf}
    \end{subfigure}
    \caption{ 
      The Cambridge $y_{23}$ parameter (left), thrust (centre) and $c$-quark 
      fragmentation function (right) plotted at parton level in $Z \to c \bar{c}$ events with 
      centre of mass energy $\sqrt{s} = 200\GeV$. We match to the LO 3-jet matrix 
      element, enable spin correlations, and use massive kinematics 
      with $m_b = 4.79\GeV$, $m_\tau = 1.78\GeV$ and 
      $m_c = 1.65\GeV$. Both the QED and QCD couplings 
      run at two loops (including the `mixed' $\mathcal{O}(\alphaQED
      \alpha_s)$ term).
      The showers are run with settings corresponding to NLL accuracy.
    }
    \label{fig:pheno-plots}
\end{figure}

To assess the phenomenological impact of the final-state QED shower, we present results for the thrust, 
Cambridge three-jet resolution parameter $y_{23}$, 
and charm-quark
fragmentation function in Fig.~\ref{fig:pheno-plots}.  
These observables are calculated at parton level for $Z \to c \bar{c}$ events at a centre of mass energy $\sqrt{s} = 200\GeV$,
with a transverse momentum cutoff $\ktcut = 0.5\GeV$ for both QED and
QCD.%
\footnote{ Since we do not consider hadronisation in this study, we do
  not simulate photon emission below the hadronisation scale
  $\ktcut = 0.5\GeV$. A more complete phenomenological study would
  include the simulation of photons emitted from hadrons.  }
We include massive kinematics ($m_b = 4.79\GeV$, 
$m_\tau = 1.78\GeV$ and $m_c = 1.65\GeV$), spin correlations and matching to the 3-jet matrix element. 
Results are presented for each of PanGlobal, $\beta = 0$ and $\beta = 0.5$, and PanLocal $\beta = 0.5$, as well 
as the ratio of the results for each of these showers to their QCD-only counterparts. 

Starting with $y_{23}$ (left-hand plot), the inclusion of QED radiation shifts the distribution towards higher values, i.e.\ towards 
events with a harder third jet. This is expected, since photon emission adds a second emission channel from the charm
quarks. Qualitatively, 
this acts like an additive correction to the QCD coupling, of relative size 
$Q_c^2 \alphaQED / (C_F \alpha_s) \simeq 2\%$.
The thrust distribution (middle plot) shows a similar effect: a shift
away from the pencil-like events  
associated with $T \to 1$ and towards more spherical events induced by a higher emission rate.
As compared to the QCD shower only, the $c$-quark fragmentation
function (right-hand plot) shows a depletion at
$x_\mathrm{charm} \to 1$ associated with increased dissipation of the
Born $c$-quarks' energy due to photon emission.
There is an increase of the fragmentation function for
$x_\mathrm{charm} \lesssim 0.7$, corresponding to Born $c$-quarks
which have emitted an energetic photon.

The average time to generate an event for each of the QCD-QED plots is approximately $10\%$ greater than its pure-QCD counterpart. 
At the end of each showering, the mean number of QED
pairs $n$ entering into the multipole correction of
Sec.~\ref{sec:multipole_algorithm} is $n \simeq 1.6$.
The average number of photons per event is about
$0.05$.

\section{Conclusions and outlook}
In this article we have formulated and implemented final-state showers
with interleaved QCD and QED emissions within the PanScales framework.
A central ingredient is an algorithm that reproduces the fully coherent
soft-photon radiation pattern while retaining a dipole-based shower
structure, without introducing negative event weights. We have incorporated
this algorithm into the PanLocal and PanGlobal showers, together with
photon splittings and the coupled two-loop running of the strong and
QED couplings.

We have validated the logarithmic accuracy of the interleaved showers
through comparisons with resummed predictions for Lund multiplicity,
global event shapes and fragmentation functions. These tests establish
NDL accuracy for multiplicity, NLL accuracy for the event shapes considered,
and single-logarithmic accuracy for fragmentation functions. An angularly
differential multiplicity test additionally verifies the full interference
structure of soft, wide-angle photon radiation, including for massive
charged particles.

We have also extended the treatment of quark and lepton masses,
three-jet matching and spin correlations to QED radiation.
Together, these developments provide a framework for incorporating
coherent QED radiation into logarithmically accurate QCD showers. 

Future work will extend the present framework to initial-state QED radiation,
which is essential for precision predictions at lepton and hadron
colliders~\cite{Frixione:2022ofv,Yost:2024mwo}. 
The multipole structure must then account for interference between radiation from incoming
and outgoing charged particles.
Further natural extensions could include a resonance-aware treatment
of electroweak production and decay, ensuring that recoil assignments
do not introduce spurious distortions of resonance line shapes (see
e.g.\ Ref.~\cite{Flower:2026lui}), and a treatment of electroweak
radiation within the shower (see e.g.\
Refs.~\cite{Christiansen:2014kba,Kleiss:2020rcg,Masouminia:2021kne}).

\section*{Acknowledgements}
We are grateful to our PanScales collaborators (Melissa van Beekveld, 
Mrinal Dasgupta, Basem El-Menoufi,
Silvia Ferrario Ravasio, Keith Hamilton, Jack Helliwell, Petr Jakubcik,
Alexander Karlberg, Marco Leit\~ao,
Pier Monni, Nicolas Schalch, Ludovic Scyboz, Alba Soto-Ontoso, Gregory Soyez, and Silvia Zanoli) 
for their work on the code, the underlying philosophy of the approach
and comments on this manuscript.
We also wish to thank Nicolas Schalch for many insightful discussions
during the course of this project, and Melissa van Beekveld and Silvia
Ferrario Ravasio for helpful comments on the manuscript.
This research was supported by the Science and Technology Facilities
Council (STFC) under grants ST/X000761/1, UKRI4236 (GPS) and a
studentship (SDB), and by the Gould-Watson Scholarship (SDB).

\appendix
\section{Proof that $0 \leq P^\gamma_\mathrm{accept} \leq 1$}
\label{app:paccept_proof}

In this appendix we prove the statement of
Sec.~\ref{sec:multipole_algorithm} that $0 \leq
P^\gamma_\mathrm{accept} \leq 1$.
The positivity 
of $P^\gamma_\mathrm{accept}$ follows from the individual positivity of $a_\mathrm{pairs}$ and $a_\mathrm{total}$.
It is easy to see that each term in $a_\mathrm{pairs}$ is itself positive, and thus the 
whole expression must be positive. The quantity $a_\mathrm{total}$ arises from soft factorisation, i.e.\ 
$4\pi\alphaQED \, a_\mathrm{total} = |M_{2n + \gamma}|^2/|M_{2n}|^2$ for a soft additional photon emission. Thus 
$a_\mathrm{total}$ must be positive. 

To prove the upper bound, it is useful to relabel our momenta 
such that the positively-charged (negatively-charged) end of dipole $i$ has momentum 
$p_i$ ($\pbar_i$) and charge $Q_i$ ($-Q_i$). The photon has momentum $k$. We then define the quantities
\begin{gather}
  J_i \equiv Q_i \, \frac{p_i}{p_i \cdot k} \qquad \Jbar_i \equiv Q_i \, \frac{\pbar_i}{\pbar_i \cdot k}
\end{gather}
such that we may write
\begin{align}
  a_\mathrm{total}(p_1, \pbar_1, \dots, k)
  &=
  \sum_{i,j}^n
  2
  \left(
    J_i \cdot \Jbar_j - \frac{1}{2} J_i \cdot J_j - \frac{1}{2} \Jbar_i \cdot \Jbar_j
  \right)=
  - \left(
    \sum_i^n \left(
      J_i - \Jbar_i
    \right)
  \right)^2.
\end{align}
Similarly, for the soft limit of the pairing approximation we have
\begin{align}
  a_\mathrm{pairs}(p_1, \pbar_1, \dots, k)
  &=
  n \, \sum_{i}^n
  2
  \left(
    J_i \cdot \Jbar_i - \frac{1}{2} J_i^2- \frac{1}{2} \Jbar_i^2
  \right)=
  -n
  \sum_i^n \left(
    J_i - \Jbar_i
  \right)^2.
\end{align}
As $P^\gamma_\mathrm{accept}$ is Lorentz-invariant, we may choose a frame in which 
$k = E_\gamma(1, 0, 0, 1)$. As $\left( J_i - \Jbar_i \right) \cdot k = 0$ for all 
$i = 1, \dots, n$, in this frame $J_i - \Jbar_i$ takes the form
\begin{equation}
  J_i - \Jbar_i
  =
  \left(a_i, \, \boldsymbol{b}_i, \, a_i\right)
\end{equation}
where $a_i \in \mathbb{R}$, $\boldsymbol{b}_i \in \mathbb{R}^2$. This implies
\begin{equation}
  P^\gamma_\mathrm{accept}
  =
  \frac{
    a_\mathrm{total}(p_1, \pbar_1, \dots, k)
  }{
    a_\mathrm{pairs}(p_1, \pbar_1, \dots, k)
  }
  =
  \frac{
    \left|\sum_i^n\boldsymbol{b}_i\right|^2
  }{
    n \, \sum_i^n \left|\boldsymbol{b}_i\right|^2
  }
  \leq 1,
\end{equation}
where the final inequality follows from the Cauchy-Schwarz inequality for each of the two 
components of $\boldsymbol{b}_i$ individually:
\begin{multline}
  \left|\sum_i^n\boldsymbol{b}_i\right|^2
  =
  \left[
    \sum_i^n  (\boldsymbol{b}_i)_x
  \right]^2
  +
  \left[
    \sum_i^n  (\boldsymbol{b}_i)_y
  \right]^2
  \leq
  n\sum_i^n (\boldsymbol{b}_i)_x^2
  +
  n\sum_i^n (\boldsymbol{b}_i)_y^2
  =
  n
  \sum_i^n \left| \boldsymbol{b}_i \right|^2
  \, .
\end{multline}

\paragraph{Generalisation to arbitrary weights.}
In fact, one may prove that a more general bound exists corresponding to assigning 
each QED dipole an arbitrary weight $w_i > 0$. Explicitly one may define,
\begin{align}
  a_\mathrm{pairs}^{\{w_i\}}(p_1, \pbar_1, \dots, k)
  &=
  2\left( \sum_i w_i \right)
  \left[
    \sum_j \frac{1}{w_j}
    \left(
      J_j \cdot \Jbar_j
      -
      \frac{1}{2} J_j^2
      -
      \frac{1}{2} \Jbar_j^2
    \right)
  \right]
  \\
  &=
  - \left( \sum_i w_i \right)
  \sum_j \frac{1}{w_j} \left( J_j - \Jbar_j \right)^2 \, ,
\end{align}
which obeys
\begin{equation}
  P^{\gamma, \, \{ w_i \}}_\mathrm{accept}
  =
  \frac{
    a_\mathrm{total}(p_1, \pbar_1, \dots, k)
  }{
    a^{\{w_i\}}_\mathrm{pairs}(p_1, \pbar_1, \dots, k)
  }
  =
  \frac{
    \left|\sum_i^n\boldsymbol{b}_i\right|^2
  }{
    (\sum_j w_j) \, \sum_i^n \left|\boldsymbol{b}_i\right|^2/w_i
  }
  \leq 1 \, .
\end{equation}
This once again holds due to the Cauchy-Schwarz inequality. 
The bound we discuss in Sec.~\ref{sec:multipole_algorithm} is the special case 
of this formula for $w_i = 1$.
A question of interest for future study is whether choosing $w_i$
based on the charge of each pair might bring optimisations.

\section{Analytic results for Lund multiplicity in interleaved QED and QCD}
\label{app:analytics-multiplicity}


Here we report the analytic calculation of the Lund multiplicity up to next-to-double-logarithmic
(NDL) accuracy in the presence of QED emissions.
For a detailed derivation in the pure QCD case,
see~\cite{Catani:1991pm, Dokshitzer:1991wu}.
When both QED and QCD emissions are present in the shower, we
define two characteristic quantities $\xi_s = \alpha_s \ln^2\left( k_{t,\mathrm{cut}}/Q\right)$
and $\xi_\QED = \alpha_\QED \ln^2\left( k_{t,\mathrm{cut}}/Q\right)$. We keep them
finite and commensurate while taking the small-coupling limit.%
\footnote{Since $L<0$, it is important to note our
  convention here that square roots of $\xi$ are always taken positive,
  $\sqrt{\xi}=-\sqrt{\alpha}\,L$, and
  $\nu=\sqrt{2C_A\xi_s/\pi}=-L\sqrt{2C_A\alpha_s/\pi}>0$.}

Using the notation introduced for the multiplicity expansion in the presence of QED in
Eq.~\eqref{eq:multiplicity-NDL-expansion}, we find that, at DL accuracy, the QED and
QCD contributions are fully decoupled, giving
\begin{align}
    h_{1,1}(\xi_s,\xi_\QED)
    = 2\left[\left(
    1+\frac{C_F}{C_A}(\cosh\nu-1)\right)
    +\frac{Q_i^2\,\xi_\QED}{\pi}
    \right]\,,
\end{align}
where $Q_i$ is the charge of the initial quark and $\nu = \sqrt{\frac{2 C_A \xi_s}{\pi}}$.
The term in parentheses corresponds to the pure QCD contribution,
while the remaining term corresponds to pure QED.
The QED contribution contains only a term linear in $\xi_\QED$, which can be understood
as follows: in QCD, the resummed DL contribution to the multiplicity is generated by nested
gluon branchings. After abelianisation, this sequence maps onto a single photon emission
because photons have no self-interactions.

To facilitate comparison with~\cite{Medves:2022ccw}, we note that the results in this
section include both legs of the dijet, whereas those in~\cite{Medves:2022ccw} are given
for a single leg. The expressions in this section are therefore larger by a factor of two.

At NDL accuracy, the contributions can be schematically divided into three separate groups:
\begin{align}
  &\notag \langle N(\alpha_s,\alpha_\QED,L) \rangle = \langle N(\alpha_s,L) \rangle^{\rm QCD}
  +\langle N(\alpha_\QED,L) \rangle^{\rm QED}
  \\
  &\hspace{5cm}+\langle N(\alpha_s,\alpha_\QED,L) \rangle^{\rm QCD\times QED}\,,
\end{align}
where the first two terms correspond to the pure QCD and QED contributions, respectively,
while the third represents branchings involving both photon and gluon emissions. We discuss
all three contributions below.
\paragraph{Pure QCD corrections.} These corrections are unaffected by QED effects and are
associated with three separate contributions: (i) strong running-coupling corrections,
(ii) flavour-diagonal hard-collinear corrections, and (iii) flavour-changing hard-collinear
corrections. These contributions are derived in detail in~\cite{Medves:2022ccw}; here we only
summarise the results for the reader's convenience. 

The three contributions add up to the total NDL pure-QCD correction,
\begin{align}
  h_{2,1}^{\rm QCD} = h_{2,1}^{\beta_0}+ h_{2,1}^{\mathrm{hc\text{-}fd}}+h_{2,1}^{\mathrm{hc\text{-}fc}}\,,
\end{align}
with the individual terms given by

\begin{subequations}\label{eq:NDL-multiplicity-QCD}
\begin{align}
h_{2,1}^{\beta_0}
&= 2\frac{C_F}{C_A}\,\frac{\beta_0^{\rm QCD}}{2}\,\sqrt{\frac{\pi}{2C_A}}
\left[(\nu^2 - 1)\sinh\nu + \nu \cosh\nu \right]\,,\label{eq:NDL-multiplicity-QCD1}
\\
h_{2,1}^{\mathrm{hc\text{-}fd}}
&= 2\frac{C_F}{C_A}\,\sqrt{\frac{C_A}{2\pi}}
\left[ 2B_q \sinh\nu + B_{gg}\,(\nu\cosh\nu - \sinh\nu) \right]\,, \label{eq:NDL-multiplicity-QCD2}
\\
h_{2,1}^{\mathrm{hc\text{-}fc}}
&=2\frac{C_F}{C_A}\,\sqrt{\frac{C_A}{2\pi}}\,B_{gq}
\left[ c_\delta\,\nu\cosh\nu + (2 - 3c_\delta)\sinh\nu + 2(c_\delta - 1)\nu \right]\,,\label{eq:NDL-multiplicity-QCD3}
\end{align}
\end{subequations}
with $c_\delta \equiv 2C_F/C_A -1$. The hard-collinear coefficients are defined as
\begin{align}
\label{eq:B-coeffs}
  B_{gg}
  & \equiv \int_0^1 \dd z \left[\frac{1}{2C_A}P_{g\to
  gg}(z)-\frac{1}{z}\right]=-\frac{11}{12},
  & B_{q}
  & \equiv \int_0^1 \dd z \left[\frac{1}{2C_F}P_{q\to qg}(z)-\frac{1}{z}\right]=
  -\frac{3}{4}\,, \nonumber \\
  B_{gq}
  &\equiv \int_0^1 \dd z\, \frac{1}{2C_A}P_{g\to q\bar q}(z)=
  \frac{n_fT_R}{3C_A},
  &&
\end{align}
where $P_{i\to jk}(z)$ are the standard DGLAP splitting functions. Thus, the flavour-diagonal NDL term~\eqref{eq:NDL-multiplicity-QCD2} corresponds
to hard corrections to gluon emission and the $g\to gg$ process, while the flavour-changing term~\eqref{eq:NDL-multiplicity-QCD3} corresponds to the $g\to q\qbar$ process followed by nested
gluon emissions.

\paragraph{Pure QED corrections.}
The corresponding pure-QED corrections can be obtained from
Eq.~\eqref{eq:NDL-multiplicity-QCD} using the abelianisation map, which implies taking the limits
\begin{align}
  \label{eq:abelianisation-map}
  C_A\longrightarrow 0,
\qquad C_F\longrightarrow Q_{f}^2,
\qquad
T_R n_f\longrightarrow
N^{(2)}\,,
\end{align}
where we once again use the notation $N^{(n)} = N_c\sum_q Q_q^n + \sum_\ell Q_\ell^n$
and $Q_{f}$ denotes the charge of a given fermion $f$.
The corresponding QED contributions then are 
\begin{subequations}\label{eq:NDL-multiplicity-QED}
\begin{align}
h_{1,2}^{\beta_0}
&=
   \frac{8 Q_i^2 \beta_0'}{3\pi} \xi_{\QED}^{3/2}\,,\label{eq:NDL-multiplicity-QED1}
\\
h_{1,2}^{\rm hc\text{-}fd}
&= \frac{ 4 Q_i^2}{\pi} B_{q}\,\xi_{\QED}^{1/2}\,,\label{eq:NDL-multiplicity-QED2}
\\
h_{1,2}^{\rm hc\text{-}fc}
&=\frac{2 Q_i^2}{3\pi^2}B_{\gamma q}\,\xi_{\QED}^{3/2}\left[N^{(2)}+N^{(4)}\frac{\xi_\QED}{5\pi}\right]\,,\label{eq:NDL-multiplicity-QED3}
\end{align}
\end{subequations}
where we have defined $B_{\gamma q} = \int_0^1 \dd z \left[z^2 + (1-z)^2 \right]=2/3$. 
The hard-collinear correction in
Eq.~\eqref{eq:NDL-multiplicity-QED2} accounts for the hard part of the photon-emission splitting function; the coefficient
$B_q = B_{q\to q \gamma}$ coincides with that for the $q\to qg$ process.
The correction in Eq.~\eqref{eq:NDL-multiplicity-QED3} corresponds to a photon splitting into an $f\fbar$ pair. The first term
in parentheses represents the case with no subsequent photon emission, while the second represents the case with one subsequent photon emission.
Summing these three contributions, we obtain the pure-QED NDL correction
\begin{align}
  h_{1,2}^{\rm QED} = h_{1,2}^{\beta_0}+ h_{1,2}^{\rm hc\text{-}fd}+h_{1,2}^{\rm hc\text{-}fc}\,.
\end{align}

\paragraph{Mixed QCD and QED corrections.}
Mixed QCD--QED contributions arise at NDL accuracy when a gluon splits into a $q\qbar$ pair
that subsequently emits a photon, or when a photon splits into a $q\qbar$ pair followed by one
or more gluon emissions. 
We denote these two contributions by $h_{1,2}^{\mathrm{mix}(g)}$ and
$h_{1,2}^{\mathrm{mix}(\gamma)}$, respectively, so that
\begin{align}
  h_{1,2}^{\rm QCD\times QED} = h_{1,2}^{\mathrm{mix}(g)}+ h_{1,2}^{\mathrm{mix}(\gamma)}\,.
\end{align}
We first consider a nested gluon cascade containing a
$g\rightarrow q\qbar$ splitting followed by a photon emission.
We will rely on
the resummation approach proposed in~\cite{Medves:2022ccw}. 
We define the differential distributions, i.e.\ the gluon and photon multiplicity
densities emitted from a single leg, as $n=-\dd N/\dd\ell$,%
\footnote{ 
The minus sign here differs from the definition given in Eq.~(3.12)
of~\cite{Medves:2022ccw}, because of the different log convention $\ell < 0 $
that we adopt.}
which for QCD and QED respectively are given by
\begin{align}
  n^{(\rm DL)}_\QCD(\ell)
  &= -\frac{C_F}{C_A}\sqrt{\frac{2C_A\alpha_s}{\pi}}
  \sinh\!\left(\sqrt{\frac{2C_A\alpha_s}{\pi}}\,\ell\right),
  & n^{(\rm DL)}_\QED(\ell) &= -\frac{2 Q_i^2 \alphaQED\ell}{\pi}\,.
\end{align}
For subsequent radiation from a single quark produced
in the splitting, we use
\begin{align}
  N^{\mathrm{(DL)}}_{q,\,\QED}(\ell) =\frac{\alphaQED Q_q^2}{\pi}\ell^2,\,\quad
  N^{\mathrm{(DL)}}_{q,\,\QCD}(\ell) =1+\frac{C_F}{C_A}
  \left[\cosh\!\left(\sqrt{\frac{2C_A\alpha_s}{\pi}}\,\ell\right)-1\right]\,,
\end{align}
\logbook{}{see
  logbook/2026-03-16-qed-validation/NDL-photon-multiplicity.nb
  for integrations performed below}
where the QED multiplicity counts photons only, while the QCD multiplicity includes the
initiating quark.
This choice allows us to retain the standard QCD answer and leave the
QED component as a purely additive one, without any double-counting of
the initiating quark.
We then follow the second line of Eq.~(3.15) of~\cite{Medves:2022ccw}
and write the first mixed NDL correction as
\begin{align}
h_{1,2}^{\mathrm{mix}(g)}
=\frac{2}{\sqrt{\alphaQED}}\int_L^0\dd\ell_1\,
n^{(\rm DL)}_\QCD(\ell_1)
\int_L^{\ell_1}\dd\ell_2\,
\frac{2\alpha_sC_A}{\pi}\frac{B_{gq}}{n_f}
\sum_q 2N^{\mathrm{(DL)}}_{q,\,\QED}(L-\ell_2)\,.
\end{align}
The integration over $\ell_1$ corresponds to nested branching from the scale $Q$ to
$e^{\ell_1}Q$, followed by gluon splitting at $e^{\ell_2}Q$ and subsequent photon emission.
The outer factor of two accounts for both hemispheres, and the inner factor of two for
both quarks after splitting.
Relative to the second line of Eq.~(3.15) of~\cite{Medves:2022ccw},
no virtual NDL correction enters this contribution,
as it
would correspond to photon emission from a gluon. Performing the integrations,
we obtain the first mixed NDL correction
\begin{align}\label{eq:NDL-multiplicity-mixed-QEDQCD1}
  h_{1,2}^{\mathrm{mix}(g)}
  = \frac{8}{\pi}\frac{C_F}{C_A}
  \sqrt{\xi_\QED}\frac{B_{gq}}{n_f}
  N^{(2)}_q
  \left[\frac{\sinh\nu}{\nu}-1-\frac{\nu^2}{6}\right]\,.
\end{align}
Following the same approach, the contribution corresponding to a photon splitting with
subsequent gluon branching reads
\begin{align}
\notag h_{1,2}^{\mathrm{mix}(\gamma)}
&=\frac{2}{\sqrt{\alphaQED}}\int_L^0\dd\ell_1\,
n^{(\rm DL)}_\QED(\ell_1)
\int_L^{\ell_1}\dd\ell_2\,
\frac{\alpha_{\mathrm{QED}}}{\pi}N_cB_{\gamma q}
\\
&\hspace{2cm}\times
\sum_qQ_q^2\,2\left[N^{\mathrm{(DL)}}_{q,\,\QCD}(L-\ell_2)-1\right]\,.
\end{align}
In the last line we subtract the case with zero gluon emissions, as it is already taken
into account in the pure-QED result, Eq.~\eqref{eq:NDL-multiplicity-QED3}. Integrating, we obtain the second mixed correction
\begin{align}\label{eq:NDL-multiplicity-mixed-QEDQCD2}
  h_{1,2}^{\mathrm{mix}(\gamma)}
  = Q_i^2\frac{8}{\pi^2}\frac{C_F}{C_A}\xi^{3/2}_{\QED} B_{\gamma q} N_c N^{(2)}_q\,
  \left[\frac{\sinh\nu}{\nu^3}-\frac{1}{\nu^2}-\frac{1}{6}\right]\,.
\end{align}
Here $N_q^{(2)}=\sum_qQ_q^2$ runs over active quarks.
The factor $Q_i^2$ accounts for emission of the parent photon from the initial quark.
\logbook{2406470e38}{Gavin's checks of the formulas are in maths/mixed-QCD-QED-multiplicity.nb}

\bibliographystyle{JHEP}
\bibliography{MC}

\end{document}

%% file: figs/dipoles-true.tex
 
\tikzset{
pattern size/.store in=\mcSize, 
pattern size = 5pt,
pattern thickness/.store in=\mcThickness, 
pattern thickness = 0.3pt,
pattern radius/.store in=\mcRadius, 
pattern radius = 1pt}
\makeatletter
\pgfutil@ifundefined{pgf@pattern@name@_v5xmeuhbc}{
\pgfdeclarepatternformonly[\mcThickness,\mcSize]{_v5xmeuhbc}
{\pgfqpoint{0pt}{-\mcThickness}}
{\pgfpoint{\mcSize}{\mcSize}}
{\pgfpoint{\mcSize}{\mcSize}}
{
\pgfsetcolor{\tikz@pattern@color}
\pgfsetlinewidth{\mcThickness}
\pgfpathmoveto{\pgfqpoint{0pt}{\mcSize}}
\pgfpathlineto{\pgfpoint{\mcSize+\mcThickness}{-\mcThickness}}
\pgfusepath{stroke}
}}
\makeatother
\tikzset{every picture/.style={line width=0.75pt}} 

\begin{tikzpicture}[x=0.75pt,y=0.75pt,yscale=-1,xscale=1]

\draw    (145.25,45.5) -- (295,90) ;
\draw [shift={(224.92,69.17)}, rotate = 196.55] [fill={rgb, 255:red, 0; green, 0; blue, 0 }  ][line width=0.08]  [draw opacity=0] (8.93,-4.29) -- (0,0) -- (8.93,4.29) -- cycle    ;
\draw    (335,120) -- (485.25,164.5) ;
\draw [shift={(403.89,140.4)}, rotate = 16.5] [fill={rgb, 255:red, 0; green, 0; blue, 0 }  ][line width=0.08]  [draw opacity=0] (8.93,-4.29) -- (0,0) -- (8.93,4.29) -- cycle    ;
\draw    (335,90) -- (485.25,45.5) ;
\draw [shift={(414.92,66.33)}, rotate = 163.5] [fill={rgb, 255:red, 0; green, 0; blue, 0 }  ][line width=0.08]  [draw opacity=0] (8.93,-4.29) -- (0,0) -- (8.93,4.29) -- cycle    ;
\draw    (145.25,165.5) -- (295,120) ;
\draw [shift={(213.91,144.64)}, rotate = 343.1] [fill={rgb, 255:red, 0; green, 0; blue, 0 }  ][line width=0.08]  [draw opacity=0] (8.93,-4.29) -- (0,0) -- (8.93,4.29) -- cycle    ;
\draw [color={rgb, 255:red, 255; green, 0; blue, 0 }  ,draw opacity=1 ] [dash pattern={on 4.5pt off 4.5pt}]  (145.25,55.5) .. controls (175.25,65) and (175.25,144.5) .. (145.25,155.5) ;
\draw [color={rgb, 255:red, 255; green, 0; blue, 0 }  ,draw opacity=1 ] [dash pattern={on 4.5pt off 4.5pt}]  (485.25,55.5) .. controls (455.25,66.5) and (455.25,145) .. (485.25,155.5) ;
\draw [color={rgb, 255:red, 255; green, 0; blue, 0 }  ,draw opacity=1 ] [dash pattern={on 4.5pt off 4.5pt}]  (175.25,164.5) .. controls (275.75,132) and (352.75,132) .. (455.25,164.5) ;
\draw [color={rgb, 255:red, 0; green, 104; blue, 255 }  ,draw opacity=1 ] [dash pattern={on 4.5pt off 4.5pt}]  (145.25,45.5) .. controls (140.75,70) and (466.75,135.5) .. (485.25,164.5) ;
\draw [color={rgb, 255:red, 255; green, 0; blue, 0 }  ,draw opacity=1 ] [dash pattern={on 4.5pt off 4.5pt}]  (175.25,44.5) .. controls (277.25,75) and (354.75,74.5) .. (455.25,44.5) ;
\draw [color={rgb, 255:red, 0; green, 104; blue, 255 }  ,draw opacity=1 ] [dash pattern={on 4.5pt off 4.5pt}]  (145.25,164.5) .. controls (195.25,125) and (425.75,91) .. (485.25,44.5) ;
\draw  [pattern=_v5xmeuhbc,pattern size=6pt,pattern thickness=0.75pt,pattern radius=0pt, pattern color={rgb, 255:red, 0; green, 0; blue, 0}] (290.25,105.5) .. controls (290.25,91.69) and (301.44,80.5) .. (315.25,80.5) .. controls (329.06,80.5) and (340.25,91.69) .. (340.25,105.5) .. controls (340.25,119.31) and (329.06,130.5) .. (315.25,130.5) .. controls (301.44,130.5) and (290.25,119.31) .. (290.25,105.5) -- cycle ;

\draw (126.25,156.5) node [anchor=north west][inner sep=0.75pt, font=\Large]   [align=left] {$\displaystyle e^{-}$};
\draw (126.25,37.5) node [anchor=north west][inner sep=0.75pt, font=\Large]   [align=left] {$\displaystyle e^{+}$};
\draw (491.25,155.5) node [anchor=north west][inner sep=0.75pt, font=\Large]   [align=left] {$\displaystyle e^{+}$};
\draw (491,32) node [anchor=north west][inner sep=0.75pt, font=\Large]   [align=left] {$\displaystyle e^{-}$};

\end{tikzpicture}

%% file: figs/dipoles-pairs.tex
 
\tikzset{
pattern size/.store in=\mcSize, 
pattern size = 5pt,
pattern thickness/.store in=\mcThickness, 
pattern thickness = 0.3pt,
pattern radius/.store in=\mcRadius, 
pattern radius = 1pt}
\makeatletter
\pgfutil@ifundefined{pgf@pattern@name@_vwlmy01q3}{
\pgfdeclarepatternformonly[\mcThickness,\mcSize]{_vwlmy01q3}
{\pgfqpoint{0pt}{-\mcThickness}}
{\pgfpoint{\mcSize}{\mcSize}}
{\pgfpoint{\mcSize}{\mcSize}}
{
\pgfsetcolor{\tikz@pattern@color}
\pgfsetlinewidth{\mcThickness}
\pgfpathmoveto{\pgfqpoint{0pt}{\mcSize}}
\pgfpathlineto{\pgfpoint{\mcSize+\mcThickness}{-\mcThickness}}
\pgfusepath{stroke}
}}
\makeatother
\tikzset{every picture/.style={line width=0.75pt}} 

\begin{tikzpicture}[x=0.75pt,y=0.75pt,yscale=-1,xscale=1]

\draw    (140,30) -- (290,75) ;
\draw [shift={(219.79,53.94)}, rotate = 196.7] [fill={rgb, 255:red, 0; green, 0; blue, 0 }  ][line width=0.08]  [draw opacity=0] (8.93,-4.29) -- (0,0) -- (8.93,4.29) -- cycle    ;
\draw    (330,105) -- (480,150) ;
\draw [shift={(398.77,125.63)}, rotate = 16.7] [fill={rgb, 255:red, 0; green, 0; blue, 0 }  ][line width=0.08]  [draw opacity=0] (8.93,-4.29) -- (0,0) -- (8.93,4.29) -- cycle    ;
\draw  [pattern=_vwlmy01q3,pattern size=6pt,pattern thickness=0.75pt,pattern radius=0pt, pattern color={rgb, 255:red, 0; green, 0; blue, 0}] (285,90) .. controls (285,76.19) and (296.19,65) .. (310,65) .. controls (323.81,65) and (335,76.19) .. (335,90) .. controls (335,103.81) and (323.81,115) .. (310,115) .. controls (296.19,115) and (285,103.81) .. (285,90) -- cycle ;
\draw    (330,75) -- (480,30) ;
\draw [shift={(409.79,51.06)}, rotate = 163.3] [fill={rgb, 255:red, 0; green, 0; blue, 0 }  ][line width=0.08]  [draw opacity=0] (8.93,-4.29) -- (0,0) -- (8.93,4.29) -- cycle    ;
\draw    (140,150) -- (290,105) ;
\draw [shift={(208.77,129.37)}, rotate = 343.3] [fill={rgb, 255:red, 0; green, 0; blue, 0 }  ][line width=0.08]  [draw opacity=0] (8.93,-4.29) -- (0,0) -- (8.93,4.29) -- cycle    ;
\draw [color={rgb, 255:red, 255; green, 0; blue, 0 }  ,draw opacity=1 ] [dash pattern={on 4.5pt off 4.5pt}]  (140,40) .. controls (170,49.5) and (170,129) .. (140,140) ;
\draw [color={rgb, 255:red, 255; green, 0; blue, 0 }  ,draw opacity=1 ] [dash pattern={on 4.5pt off 4.5pt}]  (480,40) .. controls (450,51) and (450,129.5) .. (480,140) ;

\draw (121,141) node [anchor=north west][inner sep=0.75pt, font=\Large]   [align=left] {$\displaystyle e^{-}$};
\draw (121,22) node [anchor=north west][inner sep=0.75pt, font=\Large]   [align=left] {$\displaystyle e^{+}$};
\draw (486,141) node [anchor=north west][inner sep=0.75pt, font=\Large]   [align=left] {$\displaystyle e^{+}$};
\draw (486,17) node [anchor=north west][inner sep=0.75pt, font=\Large]   [align=left] {$\displaystyle e^{-}$};

\end{tikzpicture}

%% file: figs/photon-emission-dipole-illustration.tex
\tikzset{every picture/.style={line width=1.5pt}}    

\begin{tikzpicture}[
    x=0.75pt,
    y=0.75pt,
    yscale=-1,
    xscale=1,
    line cap=round,
    line join=round]

\draw [color=dipolered  ,draw opacity=1 ] (100,190) -- (250,190) ;
\draw [color=dipoleblue  ,draw opacity=1 ]   (100,180) -- (170,180) -- (170,120) ;
\draw [color=dipoleblue  ,draw opacity=1 ]   (250,180) -- (180,180) -- (180,120) ;
\draw [color=dipolegreen  ,draw opacity=1 ] (100,185) -- (250,185) ;

\draw (88,180) node [anchor=north west][inner sep=0.75pt]    {$q$};
\draw (252,177) node [anchor=north west][inner sep=0.75pt]    {$\overline{q}$};
\draw (169,105) node [anchor=north west][inner sep=0.75pt]    {$\gamma $};

\end{tikzpicture}

%% file: figs/multiple-photon-emission-dipole-illustration.tex
\tikzset{every picture/.style={line width=1.5pt}}

\begin{tikzpicture}[
    x=0.75pt,
    y=0.75pt,
    yscale=-1,
    xscale=1,
    line cap=round,
    line join=round]

\draw[
    color=dipolered,
    draw opacity=1
] (80,170) -- (310,170);

\draw[
    color=dipoleblue,
    draw opacity=1
] (80,160) -- (150,160) -- (150,100);

\draw[
    color=dipoleblue,
    draw opacity=1
] (160,100) -- (160,160) -- (230,160);

\draw[
    color=dipoleblue,
    draw opacity=1
] (310,160) -- (240,160) -- (240,100);

\draw[
    color=dipoleblue,
    draw opacity=1
] (230,100) -- (230,160);

\draw[
    color=dipolegreen,
    draw opacity=1
] (80,165) -- (310,165);

\draw (66,159.4) node [anchor=north west][inner sep=0.75pt] {$q$};
\draw (314,156.4) node [anchor=north west][inner sep=0.75pt] {$\overline{q}$};
\draw (148,84) node [anchor=north west][inner sep=0.75pt] {$\gamma$};
\draw (228,84) node [anchor=north west][inner sep=0.75pt] {$\gamma$};

\end{tikzpicture}

%% file: figs/photon-splitting-dipole-illustration.tex
\tikzset{every picture/.style={line width=1.5pt}}

\begin{tikzpicture}[
    x=0.75pt,
    y=0.75pt,
    yscale=-1,
    xscale=1,
    line cap=round,
    line join=round]

\draw [color=dipolered, draw opacity=1]
  (121,214) -- (271,214);

\draw [color=dipoleblue, draw opacity=1]
  (121,204) -- (191,204) -- (191,164) -- (151,124);

\draw [color=dipoleblue, draw opacity=1]
  (271,204) -- (201,204) -- (201,164) -- (241,124);

\draw [color=dipolegreen, draw opacity=1]
  (121,209) -- (271,209);

\draw [color=dipolegreen, draw opacity=1]
  (236,119) -- (196,159) -- (156,119);

\draw (107,203.4) node [anchor=north west][inner sep=0.75pt] {$q$};
\draw (275,200.4) node [anchor=north west][inner sep=0.75pt] {$\overline{q}$};
\draw (146,107) node [anchor=north west][inner sep=0.75pt] {$\ell$};
\draw (238,104) node [anchor=north west][inner sep=0.75pt] {$\overline{\ell}$};

\end{tikzpicture}

%% file: figs/photon-splitting-then-emission-dipole-illustration.tex
\tikzset{every picture/.style={line width=1.5pt}}

\begin{tikzpicture}[
    x=0.75pt,
    y=0.75pt,
    yscale=-1,
    xscale=1,
    line cap=round,
    line join=round
]

\draw[
    color=dipolered,
    draw opacity=1
] (100,205) -- (250,205);

\draw[
    color=dipoleblue,
    draw opacity=1
] (100,195) -- (170,195) -- (170,155) -- (130,115);

\draw[
    color=dipoleblue,
    draw opacity=1
] (250,195) -- (180,195) -- (180,155) -- (220,115);

\draw[
    color=dipolegreen,
    draw opacity=1
] (100,200) -- (250,200);

\draw[
    color=dipolegreen,
    draw opacity=1
] (135,110) -- (175,150);

\draw[
    color=dipolegreen,
    draw opacity=1
] (215,110) -- (181.5,143.5) -- (175,150);

\draw[
    color=dipoleblue,
    draw opacity=1
] (170,135) -- (140,105);

\draw[
    color=dipoleblue,
    draw opacity=1
] (170,135) -- (170,85);

\draw[
    color=dipoleblue,
    draw opacity=1
] (180,135) -- (210,105);

\draw[
    color=dipoleblue,
    draw opacity=1
] (180,135) -- (180,85);

\draw (85,193.4) node [anchor=north west][inner sep=0.75pt] {$q$};
\draw (254,190.4) node [anchor=north west][inner sep=0.75pt] {$\overline{q}$};
\draw (126,96.4) node [anchor=north west][inner sep=0.75pt] {$\ell$};
\draw (214,93.4) node [anchor=north west][inner sep=0.75pt] {$\overline{\ell}$};
\draw (168,69.4) node [anchor=north west][inner sep=0.75pt] {$\gamma$};

\end{tikzpicture}